\documentclass[10pt,aps,prb,onecolumn,showpacs,floatfix,longbibliography,superscriptaddress,nofootinbib]{revtex4-2}
\usepackage{graphicx,amsfonts,amssymb,amsmath}
\usepackage[percent]{overpic}
\usepackage{textcomp} 
\usepackage{esint}
\usepackage[english]{babel}
\usepackage{afterpage}
\usepackage{bbold}
\usepackage{soul}  
\usepackage[dvipsnames]{xcolor}
\usepackage[colorlinks,linktocpage,citecolor=blue,linkcolor=red,urlcolor=blue]{hyperref}

\newcommand{\diagfig}[2][1.75cm]{%
    \vcenter{\hbox{\includegraphics[height=#1]{#2}}}%
}

 \usepackage[todonotes={textsize=scriptsize}]{changes}

\definechangesauthor[name=Adam, color=ForestGreen]{AR}
\definechangesauthor[name=Ivan,color=Magenta]{IB}
\definechangesauthor[name=Yaniss,color=BrickRed]{YR}

\def\btau{\boldsymbol{\tau}}
\def\bomega{\boldsymbol{\omega}}
\def\x{\mathbf{x}}
\def\y{\mathbf{y}}
\def\tlfp{\tilde{\lambda}_\star}
\def\tdfp{\tilde{\Delta}_\star}
\def\twfp{\tilde{W}_\star}
\def\tgfp{\tilde{\mathbf{g}}_{0,\star}}
\def\txfp{\tilde{\mathbf{X}}_{1,\star}}

\begin{document}

\title{Testing particle-hole symmetry restoration at the
superfluid--Bose-glass transition beyond the
double-\texorpdfstring{$\epsilon$}{ε} expansion}

\author{Yaniss Rabahi}
\affiliation{Univ. Lille, CNRS, UMR 8523 -- PhLAM -- Laboratoire de Physique
des Lasers Atomes et Mol\'ecules, F-59000 Lille, France}

\author{Ivan Balog}
 \affiliation{Institute of Physics, Bijeni\v{c}ka cesta 46, HR-10001 Zagreb, Croatia}

 \author{Adam Ran\c con}
\affiliation{Univ. Lille, CNRS, UMR 8523 -- PhLAM -- Laboratoire de Physique
des Lasers Atomes et Mol\'ecules, F-59000 Lille, France}
\affiliation{Institut Universitaire de France}

\begin{abstract}
The nature of the Bose-glass--superfluid quantum phase transition of disordered bosons remains unsettled in dimensions greater than one. The main field-theoretical proposal by Mukhopadhyay and Weichman  [Phys. Rev. Lett. {\bf 76}, 2977 (1996)] is a critical theory that is only statistically particle-hole symmetric (SPH), i.e., particle-hole symmetry is emergent on average. This scenario is based on a double-$\epsilon$ expansion, where the dimensionality of space is $4-\epsilon-\epsilon_\tau$ and the dimension of imaginary time is $\epsilon_\tau$. We derive renormalization-group flow equations that are non-perturbative in the double-$\epsilon$ expansion parameters while reproducing the known perturbative equations in the appropriate limit. Under the same scaling assumptions used in that approach, we recover the corresponding symmetry-restoration scenario. We then show that this scenario is not self-consistent, since the disorder coupling associated with statistical particle-hole symmetry is not perturbatively small. Reorganizing the double-$\epsilon$ expansion to retain this finite coupling, we find that the fixed point becomes complex before it becomes physically admissible.
No physically admissible SPH fixed point is thus found in either the corrected perturbative equations or the full non-perturbative equations.
Beyond the double-$\epsilon$ expansion, we find particle-hole asymmetric fixed points with a single relevant direction in two different truncations of the effective action. While this suggests that particle-hole asymmetry may survive at criticality, both approximations violate the Chayes bound for the correlation length exponent in three dimensions. Settling this question will likely require retaining the full field dependence of the disorder cumulant.

\end{abstract}

\maketitle

\section{Introduction}
\label{sec:intro}

The interplay of interactions and disorder in quantum Bose systems has been extensively studied since the seminal work of Fisher  \emph{et al.} \cite{Fisher1989}, who introduced the concept of the Bose-glass and discussed the quantum phase transition between this compressible insulating phase and the superfluid phase.
Beyond its theoretical interest, this problem is directly relevant to a broad range of experimental systems, including $^4$He in porous media \cite{Chan1988}, disorder-tuned superconductor-insulator transitions in thin films \cite{Hebard1990}, ultracold atoms in disordered optical potentials \cite{Fallani2007,Deissler2010}, and field-induced bosonic quasiparticles in disordered quantum magnets \cite{Yu2012,Yu2012Nature}.

Despite more than three decades of work, the critical theory of the Bose-glass--superfluid transition remains unsettled. The original analysis describes the transition in the standard framework of continuous quantum phase transitions \`a la Wilson \cite{Fisher1989}, but some of its central conclusions have remained controversial: most notably the status of the relation $z=d$, where $z$ is the dynamical exponent and $d$ is the dimension of space \cite{Weichman2007}, and the standard scaling associated with a quantum critical point \cite{Yu2012,Yao2014,Fan2024}. On the numerical side, extensive simulations have established much of the phase diagram, while the values of the critical exponents, and in particular $z$, are still debated \cite{Hitchcock2006,Yu2012,Yao2014,Meier2012,AlvarezZuniga2015,Ng2015,Fan2024}.  On the analytical side, the absence of a controlled expansion has made it difficult to determine the correct fixed point describing the transition \cite{Weichman2008a}.

The main analytical attempt to formulate a concrete fixed-point scenario for the generic dirty-boson transition is due to Weichman and his collaborators \cite{Weichman1988,Fisher1989,Mukhopadhyay1996,Weichman2008}. Because the disorder is static, it appears in the effective classical description as columnar disorder in imaginary time, so the natural perturbative construction is not a standard single-\(\epsilon\) expansion but a double expansion in $\epsilon=4-d-\epsilon_\tau$ and in the time-like dimensionality \(\epsilon_\tau\), namely an expansion about weakly extended disorder columns \cite{Boyanovsky1982,Dorogovtsev1980}. Within this framework, they proposed that the physical dirty-boson transition is controlled by a fixed point that is only statistically particle-hole symmetric after coarse graining \cite{Mukhopadhyay1996,Weichman2008}. The main weakness of this scenario, which we hereafter refer to as the SPH scenario, is that the statistically particle-hole symmetric fixed point becomes the most stable one only for a finite value of $\epsilon_\tau$ ($\epsilon_\tau>2/3$ at $\epsilon=0$), where the double-$\epsilon$ expansion is no longer controlled.

In this work, we revisit this problem using the non-perturbative renormalization group (NPRG) \cite{Berges2002,Dupuis2021}, adapted to disordered systems \cite{Tarjus2020}. This approach has been applied in particular to the random-field Ising model \cite{Tarjus2008,Tissier2008,Tissier2012,Tissier2012a,Balog2026ActivatedDynamics}, random elastic manifolds \cite{Balog2019} and one-dimensional disordered bosons \cite{Dupuis2019,Dupuis2020,Daviet2020,Daviet2021,grisonBoseGlassManybody2026}.

We first use the NPRG flow equations to recover the perturbative results of Weichman and collaborators and show that the double-$\epsilon$ expansion underlying the SPH scenario is not self-consistent. We then investigate the fixed-point structure at $\epsilon_\tau=1$ without resorting to a dimensional expansion.

The paper is organized as follows. In Sec.~\ref{sec:model}, we introduce the model and in Sec.~\ref{sec:method} our approximation of the effective action. We revisit the double-$\epsilon$ expansion in Sec.~\ref{sec:double-expansion} and discuss the non-perturbative results at $\epsilon_\tau=1$ in Sec.~\ref{sec:non-perturbative}. We conclude in Sec.~\ref{sec:conclusion}. The derivation of the flow equations is given in Appendices~\ref{app:db-flows} and~\ref{app:finite_eps_tau}, and their perturbative expansion in Appendix~\ref{app:db-double-expansion}.

\section{Model}
\label{sec:model}

We consider the low-energy action of disordered bosons in $d$ dimensions at zero temperature,
\begin{equation}
\begin{split}
    S_0=\int_{\x \btau}\left\{|\nabla\psi|^{2}-\psi^{*}[\nabla_{\btau}-\mathbf{g}(\x)/2]^{2}\psi+r(\x)|\psi|^{2}+\frac{1}{2}u|\psi|^{4}\right\},
\end{split}
\end{equation}
where $\int_\x=\int d^{d}x$, $\int_{\btau} =\int d^{\epsilon_{\tau}}\tau$,  $\psi(\x,\btau)$ is a complex bosonic field with interaction strength $u$, and $\btau$ is the imaginary-time coordinate, extended to an $\epsilon_\tau$-dimensional vector (the physical case is $\epsilon_\tau=1$). The disorder enters through $r(\mathbf{x})=r_{0}+\delta r(\mathbf{x})$ and $\mathbf{g}(\mathbf{x})=\mathbf{g}_{0}+\delta\mathbf{g}(\mathbf{x})$, with averages $\overline{r(\mathbf{x})}=r_0$ and $\overline{\mathbf{g}(\mathbf{x})}=\mathbf{g}_{0}$ (the overbar denotes disorder averaging). Importantly, the disorder is perfectly correlated in imaginary time. When $\mathbf{g}=0$, the system is exactly particle-hole symmetric, while $\mathbf{g}_{0}=0$ and $\delta\mathbf{g}(\mathbf{x})\neq 0$ corresponds to the case where particle-hole symmetry holds only on average. This Gaussian disorder corresponds, for instance, to random on-site energies. On the other hand, the ``random mass'' disorder $r(\x)$ does not break particle-hole symmetry, corresponding for instance to random hopping. The quantum phase transition is controlled by the parameter $r_0$.

We introduce $n$ copies of the model before averaging over disorder to obtain the multicopy action \cite{ledoussalFunctionalRenormalizationGroup2004}
\begin{equation}
\begin{split}
S &={} \sum_{\alpha}\int_{\x \btau}\Bigg[\lvert \nabla_{\btau}\psi_{\alpha}\rvert^{2} + \mathbf{g}_{0}\cdot\psi^{*}_{\alpha}\nabla_{\btau}\psi_{\alpha}  + \lvert\nabla\psi_{\alpha}\rvert^{2} + r_{0}\lvert\psi_{\alpha}\rvert^{2} + \frac{1}{2}u\lvert\psi_{\alpha}\rvert^{4} \Bigg]
 -\frac{1}{2}\sum_{\alpha,\beta}\int_{\x \btau \btau'}\Big[ \Delta_r\lvert\psi_{\alpha}(\mathbf{x},\btau)\rvert^{2}\lvert\psi_{\beta}(\mathbf{x},\btau')\rvert^{2} \\
&+ \Delta_g\big[\psi_\alpha^{*}\nabla_{\btau}\psi_\alpha - \frac{\mathbf{g}_{0}}{2}\lvert\psi_\alpha\rvert^{2}\big](\mathbf{x},\btau)\cdot\big[\psi_\beta^{*}\nabla_{\btau'}\psi_\beta - \frac{\mathbf{g}_{0}}{2}\lvert\psi_\beta\rvert^{2}\big](\mathbf{x},\btau') \Big].
\end{split}
\label{eq:multicopy_bare}
\end{equation}
where $\alpha,\beta=1,\ldots,n$ are copy indices. The constant mass shift $-\frac{1}{4}\left[\mathbf{g}_0^2+\overline{\delta \mathbf{g}(x)^2}\right]$ has been absorbed into the redefinition of $r_0$ in Eq.~\eqref{eq:multicopy_bare}. We have assumed that $\delta\tilde r(\mathbf{x})$, defined by
\[
\delta\tilde r(\mathbf{x})=\delta r(\mathbf{x})-\frac{\delta\mathbf{g}(\mathbf{x})^2-\overline{\delta\mathbf{g}(\mathbf{x})^2}}{4},
\]
and $\delta\mathbf{g}(\mathbf{x})$ are independent Gaussian random fields with zero mean and variances
\[
\begin{aligned}
\overline{\delta\tilde r(\mathbf{x})\delta\tilde r(\mathbf{y})}&=\Delta_r\delta(\mathbf{x}-\mathbf{y}),\\
\overline{\delta g_\mu(\mathbf{x})\delta g_\nu(\mathbf{y})}&=\Delta_g\delta(\mathbf{x}-\mathbf{y})\delta_{\mu\nu}.
\end{aligned}
\]
Because the disorder is perfectly correlated in imaginary time, the two-copy terms involve independent integrations over $\btau$ and $\btau'$  (we will always associate $\alpha$ with unprimed coordinates $\btau$ or $\bomega$, and $\beta$ with primed ones).

The quantity we consider is the effective action 
\begin{equation}
\Gamma[\{(\phi_\alpha,\phi^*_\alpha)\}] = -\ln \mathcal{Z}[\{(J_\alpha,J^*_\alpha)\}] + \sum_\alpha  \int_{\x \btau} (J^*_\alpha\phi_\alpha+J_\alpha\phi^*_\alpha),
\end{equation}
which is defined as the Legendre transform of the logarithm of the partition function $\ln \mathcal{Z}[\{(J_\alpha,J^*_\alpha)\}]$. Here $J_\alpha$ and $J^*_\alpha$ denote complex external sources coupled linearly to the fields $\psi^*_\alpha$ and $\psi_\alpha$ respectively, so that the expectation value is $\phi_\alpha(\x,\btau)=\langle \psi_\alpha(\x,\btau)\rangle=\delta \ln \mathcal{Z}[\{(J_\alpha,J^*_\alpha)\}]/\delta J^*_\alpha(\x,\btau)$. In the following, to simplify the notation, we will use $\Gamma[\{\phi_\alpha\}]\equiv\Gamma[\{(\phi_\alpha,\phi^*_\alpha)\}]$. We compute $\Gamma[\{\phi_\alpha\}]$ within the NPRG framework, in which fluctuation modes are progressively integrated out. In practice, we introduce a scale-dependent effective action $\Gamma_k[\{\phi_\alpha\}]$ that includes fluctuations with momenta between a running scale $k$ and the ultraviolet scale $\Lambda$. This is done by adding to the microscopic action $S$ the infrared regulator term
\begin{equation*}
\Delta S_k[\{\psi_\alpha\}]=\sum_\alpha\int_{\x\y\btau}\psi_\alpha^*(\x,\btau)R_k(|\x-\y|)\psi_\alpha(\y,\btau),
\end{equation*}
with $R_k$ the regulator function. The effective action of the original model is recovered in the limit $k\to0$, while at the ultraviolet scale $k=\Lambda$ the regulator is chosen such that fluctuations are frozen and $\Gamma_\Lambda[\{\phi_\alpha\}]=S[\{\phi_\alpha\}]$. The functional $\Gamma_k$ obeys an exact flow equation interpolating between $\Gamma_\Lambda$ and $\Gamma_{k=0}$, which in practice must be solved approximately.

\section{non-perturbative renormalization group}
\label{sec:method}

Following standard treatments of disordered systems \cite{Tarjus2008}, we expand the effective action in free copies and truncate to second order
\begin{equation}
\Gamma_k[\{\phi_\alpha\}] = \sum_\alpha \Gamma_{1,k}[\phi_\alpha] - \frac{1}{2}\sum_{\alpha,\beta} \Gamma_{2,k}[\phi_\alpha,\phi_\beta],
\label{eq:copyexpansiongamma}
\end{equation}
with the ansatz
\begin{equation}
    \begin{split}
      \Gamma_{1,k}[\phi_\alpha] ={}& \int_{\x \btau}\Bigg[Z_{\tau,k}\lvert \nabla_{\btau}\phi_{\alpha}\rvert^{2} + \mathbf{g}_{0,k}\cdot\phi_{\alpha}^{*}\nabla_{\btau}\phi_{\alpha}  + Z_{x,k}\lvert\nabla\phi_{\alpha}\rvert^{2} + U_k(\rho_\alpha)\Bigg],
\\
\Gamma_{2,k}[\phi_\alpha,\phi_\beta]&=\int_{\x \btau \btau'}\Big[ V_k(\rho_\alpha,\rho_\beta) + \frac{W_k(\rho_\alpha,\rho_\beta)}{2} \phi_\alpha^{*}\nabla_{\btau}\phi_\alpha\cdot\phi_\beta^{*}\nabla_{\btau'}\phi_\beta +\frac{\mathbf{X}_k(\rho_\alpha)}{2}\cdot\phi_\beta^{*}\nabla_{\btau'}\phi_\beta+\phi_\alpha^{*}\nabla_{\btau}\phi_\alpha\cdot\frac{\mathbf{X}_k(\rho_\beta)}{2}
\Big],
    \end{split}
    \label{eq:ansatz}
\end{equation}
where $\rho_\alpha=\lvert\phi_{\alpha}(\x,\tau)\rvert^{2}$ and $\rho_\beta=\lvert\phi_{\beta}(\x,\tau')\rvert^{2}$ are the $U(1)$ invariants. Finally, we expand the various functions about the minimum of the effective potential, located at $\rho_{0,k}$: $U_k(\rho_\alpha)=\frac{\lambda_k}2(\rho_\alpha-\rho_{0,k})^2$, $V_k(\rho_\alpha,\rho_\beta)=\Delta_k(\rho_\alpha-\rho_{0,k})(\rho_\beta-\rho_{0,k})$, $W_k(\rho_\alpha,\rho_\beta)=W_k\equiv W_k(\rho_{0,k},\rho_{0,k})$ and $\mathbf{X}_k(\rho_\alpha)=\mathbf{X}_{1,k}(\rho_\alpha-\rho_{0,k})$. In the two-copy effective action, we retain the frequency-dependent disorder terms considered in the SPH scenario and neglect terms involving spatial derivatives. Comparing with the variances as defined in Eq.~\eqref{eq:multicopy_bare}, we obtain the initial conditions for the disorder couplings:
\begin{equation}
\Delta_\Lambda=\Delta_r+\frac{\mathbf{g}_0^2}{4}\Delta_g,
\quad W_\Lambda=2\Delta_g,
\quad \mathbf{X}_{1,\Lambda}=-\mathbf{g}_0\Delta_g.
\end{equation}

Let us now focus on the SPH scenario, in which particle-hole symmetry is statistically restored at criticality. If the transition is a standard continuous quantum phase transition, we expect the various coupling constants to reach a fixed point when properly normalized in terms of the RG scale $k$. We thus introduce dimensionless quantities $\tilde\x=k\x$, $\tilde\btau=k\sqrt{Z_{x,k}/Z_{\tau,k}}\btau$ and
\begin{equation}
\begin{split}
    \tilde{\rho}_{0,k}
    &=k^{2-d-\epsilon_\tau}Z_{x,k}^{1-\epsilon_\tau/2}Z_{\tau,k}^{\epsilon_\tau/2}\,\rho_{0,k},\\
    \tilde{\lambda}_k
    &=k^{d+\epsilon_\tau-4}
    Z_{x,k}^{\epsilon_\tau/2-2} Z_{\tau,k}^{-\epsilon_\tau/2}
    \lambda_k,\\
    \tilde{\Delta}_k
    &=k^{d-4}Z_{x,k}^{-2}\Delta_k,\\
    \tilde{\mathbf{g}}_{0,k}
    &=k^{-1}(Z_{x,k}Z_{\tau,k})^{-1/2}\mathbf{g}_{0,k},\\
    \tilde{\mathbf{X}}_{1,k}
    &=k^{d-3}Z_{x,k}^{-3/2}Z_{\tau,k}^{-1/2}\mathbf{X}_{1,k},\\
    \tilde{W}_k
    &=k^{d-2}(Z_{x,k}Z_{\tau,k})^{-1}W_k.
\label{eq:dimensionless-physical}
\end{split}
\end{equation}

Then the critical point is characterized by a fixed point, i.e. $\tilde\rho_{0,k}\to  \tilde\rho_{0,\star}$, etc., while the wavefunction renormalizations are expected to scale as $Z_{x,k}\propto k^{-\eta}$ and $Z_{\tau,k}\propto k^{-\eta_\tau}$, defining the anomalous dimensions and the dynamical exponent $z=1-\frac{\eta-\eta_\tau}{2}$. Within our truncation, the SPH fixed point is characterized by $\tgfp=\txfp=0$ and $\tilde W_\star>0$, whereas at the exactly particle-hole symmetric (EPH) fixed point, $\tilde W_\star=0$ as well.

A fixed point describing the transition must have a single relevant direction, associated with the tuning of $r_0$ in Eq.~\eqref{eq:multicopy_bare}, or equivalently of $\rho_{0,k=\Lambda}$. By power counting, $\tilde W_k$ and $Z_{\tau,k}$ are less relevant than $\tilde{\mathbf{g}}_{0,k}$ and $\tilde{\mathbf{X}}_{1,k}$. The SPH scenario relies on the latter two couplings becoming irrelevant as $\epsilon_\tau$ increases, so that the SPH fixed point governs the transition.

\section{Revisiting the double-\texorpdfstring{$\epsilon$}{epsilon} expansion}
\label{sec:double-expansion}

\begin{figure}[t]
\centering
\begin{align}
&    \partial_k \Gamma_{1,k}[\phi_\alpha]
    =
    \frac{1}{2}
    \Bigg\{
    -\tilde{\partial}_k
    \diagfig{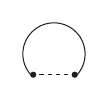}+
    \diagfig{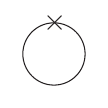}
    \Bigg\}, \label{eq:flow_Gamma1_general}
\\
    &    \partial_k \Gamma_{2,k}[\phi_\alpha,\phi_\beta]
    =
    \frac{\tilde{\partial}_k}{2}
    \mathrm{Tr}
    \Bigg\{
       \diagfig{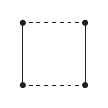}
    +
    2\diagfig{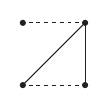}
    \nonumber
    +
    2\diagfig{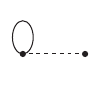}
    \Bigg\}. \label{eq:flow_Gamma2_general}
\end{align}
\caption{Diagrammatic representation of the flow equations of the one- and two-copy effective actions. Solid lines represent one-copy propagators, while dots connected by a dashed line represent vertices of the two-copy effective action. The cross represents an insertion of $\partial_k R_k$. The derivative $\tilde\partial_k$ acts only on $R_k$.}
\label{fig:diagrams}
\end{figure}

We have obtained the flow equations of the various coupling constants as functions of $d$ and $\epsilon_\tau$, as discussed in Appendices \ref{app:db-flows} and \ref{app:finite_eps_tau}. The flow equations of the one- and two-copy effective actions are represented diagrammatically in Fig.~\ref{fig:diagrams}. Disorder vertices are represented by dots connected by a dashed line (each dot representing one copy). Importantly, the flow of the one-copy effective action is exact and linear in the two-copy vertices, while that of the two-copy effective action is at most quadratic in these vertices once the third cumulant is neglected. However, this does not mean that the flows are perturbative in the disorder, as the equation for the anomalous dimension, obtained from that of $Z_{x,k}$, is generically of the form $\eta_k = A_k + B_k \eta_k$, with $B_k$ linear in the disorder vertices, and so $\eta_k$ is generically of infinite order in the disorder \cite{Dupuis2020}. The results presented below were obtained using a regulator function in momentum space $R_k(\mathbf{q})=Z_{x,k}(k^2-\mathbf{q}^2)\theta(k^2-\mathbf{q}^2)$, with $\theta$ the Heaviside function, but we have checked that our results are robust against a change of regulator.

The perturbative calculation of Ref.~\cite{Mukhopadhyay1996} is recovered by performing an expansion in $\epsilon,\epsilon_\tau$, with $d=4-\epsilon-\epsilon_\tau$, assuming $\tlfp,\tdfp,\twfp$ of order $\epsilon,\epsilon_\tau$ and $\tgfp=\txfp=0$. The $\beta$-functions read, with $t=\ln(k/\Lambda)$ and $v_d=\frac{1}{2^{d+1}\pi^{d/2}\Gamma(d/2)}$,
\begin{equation}
\begin{split}
\partial_t \tilde{\rho}_{0,k} ={}& -2\tilde{\rho}_{0,k}
-\frac{2v_d(\tilde{\Delta}_k-2\tilde{\lambda}_k)}{\tilde{\lambda}_k}, \\
\partial_t \tilde{\lambda}_k ={}& -\epsilon\tilde{\lambda}_k
+4v_d\tilde{\lambda}_k\left(5\tilde{\lambda}_k-6\tilde{\Delta}_k\right), \\
\partial_t \tilde{\Delta}_k ={}& -(\epsilon+\epsilon_\tau)\tilde{\Delta}_k
+16v_d\tilde{\Delta}_k\left(\tilde{\lambda}_k-\tilde{\Delta}_k\right), \\
\partial_t \tilde{W}_k ={}& (2-\epsilon-\epsilon_\tau)\tilde{W}_k
+v_d\tilde{W}_k\left(\tilde{W}_k-20\tilde{\Delta}_k\right). 
\end{split}
\label{eq:flowW}
\end{equation}
At this order, the flow equations of $\tilde{\lambda}_k$ and $\tilde{\Delta}_k$, as well as the coefficient of the $\tilde W_k\tilde\Delta_k$ term in the flow of $\tilde W_k$, are independent of the regulator. The regulator dependence of the $\tilde W_k^2$ term can be absorbed into a redefinition of $\tilde W_k$ (see App.~\ref{app:db-double-expansion}).

We find two fixed points: an exactly particle-hole symmetric (EPH) fixed point with $\twfp=0$ and an SPH fixed point with $\twfp=\frac{-8 + 9 \epsilon + 29 \epsilon_\tau}{4 v_d}$. In both cases, $\tilde{\rho}_{0,\star} =\frac{v_d(3\epsilon+7\epsilon_\tau)}{2(\epsilon+3\epsilon_\tau)}$, $\tilde{\lambda}_\star = \frac{\epsilon+3\epsilon_\tau}{8v_d}$, $\tilde{\Delta}_\star = \frac{\epsilon+5\epsilon_\tau}{16v_d}$. One finds that the SPH fixed point becomes more stable than the EPH one for $\epsilon_\tau> \epsilon_{\tau,c}=\frac{8-9\epsilon}{29}$. Furthermore, the SPH fixed point then becomes physically admissible (with $\twfp\geq0$) at $\epsilon_{\tau,c}$.  Finally, the stability of this fixed point with respect to particle-hole symmetry breaking is found by looking at the flow of $\tilde{\mathbf{g}}_{0,k}$ around $\tgfp=0$ at leading order,
\begin{equation}
    \partial_t \tilde{\mathbf{g}}_{0,k} ={} -\tilde{\mathbf{g}}_{0,k}
+\frac{v_d}{2}\left(\tilde{W}_k-4\tilde{\Delta}_k\right)\tilde{\mathbf{g}}_{0,k}+\mathcal O(\tilde{\mathbf{g}}_{0,k}^2).
\end{equation}
One finds that the SPH fixed point is the most stable critical fixed point when $\epsilon_\tau> \epsilon_{\tau,1}=\frac{2-\epsilon}{3}$, which could then be the correct fixed point to describe the superfluid--Bose-glass transition. A weakness of the argument is that the changes of stability only happen at finite values of $\epsilon_\tau$, even for $\epsilon=0$, for which the double-$\epsilon$ expansion is not under control.
A more fundamental problem with this scenario is that the double-$\epsilon$ expansion is not self-consistent. Indeed, its derivation assumes that $\tilde W_\star$ is of order $\epsilon,\epsilon_\tau$, whereas the SPH fixed point has $\tilde W_\star=-2/v_4$ at $\epsilon=\epsilon_\tau=0$. The coupling $\tilde W_\star$ becomes small only near $\epsilon_\tau\simeq\epsilon_{\tau,c}$, where $\tilde\lambda_\star$ and $\tilde\Delta_\star$ are no longer perturbatively small. Thus, the SPH fixed point cannot be consistently described within the assumed perturbative expansion, calling into question the construction of Ref.~\cite{Mukhopadhyay1996}.

\begin{figure}[t]
\centering
\includegraphics[width=0.6\columnwidth]{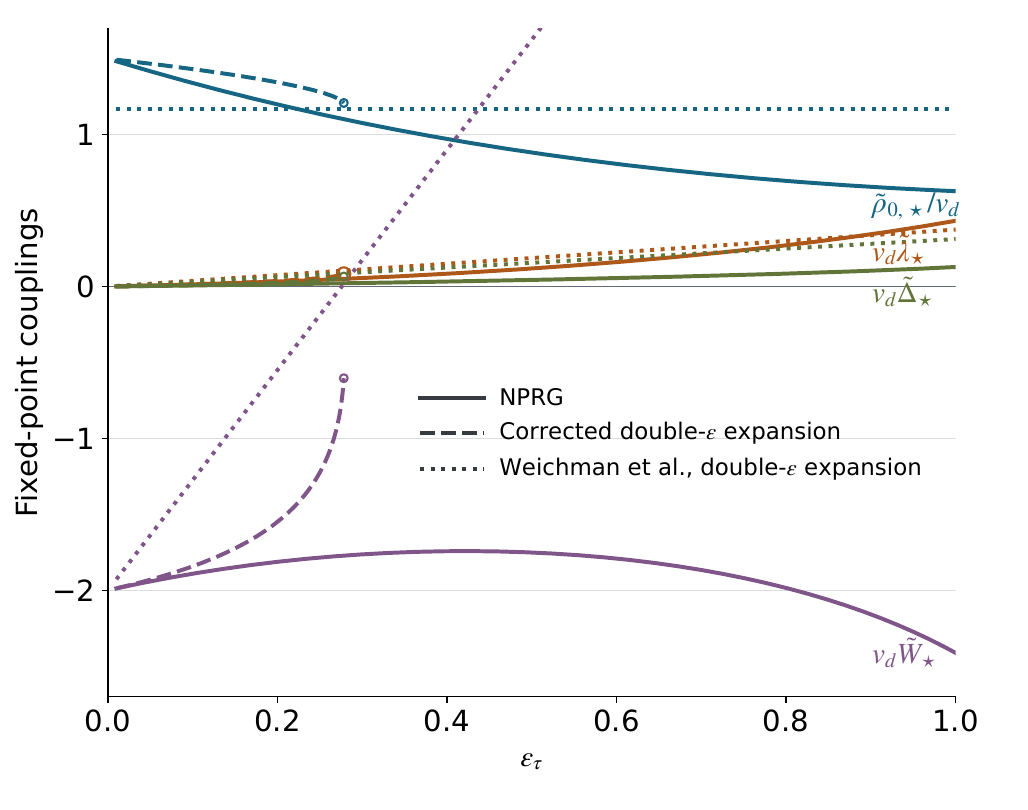}
\caption{
Fixed-point values of the couplings as functions of $\epsilon_\tau$ for $\epsilon=0$ ($d=4-\epsilon_\tau$).
Solid lines show the solutions of the NPRG fixed-point equations, dashed lines the corrected double-$\epsilon$ expansion \eqref{eq:double_corrected}, and dotted lines the original double-$\epsilon$ expansion, Eq.~\eqref{eq:flowW}.
The corrected expansion yields a fixed point that becomes complex at $\epsilon_{\tau,2}=(8-2\sqrt{10})/6\simeq 0.28$, indicated by open circles.}
\label{fig:fp}
\end{figure}

Our NPRG equations are not restricted to a perturbative expansion in $\epsilon$ and $\epsilon_\tau$, and therefore allow us to reconsider the fixed-point equations without assuming that $\tilde W_\star$ is small.  Assuming that only $\tilde{\lambda}_\star$ and $\tilde{\Delta}_\star$ are of order $\epsilon,\epsilon_\tau$, we obtain the following flow equations (those of $\tilde\rho_{0,k}$ and $\tilde\Delta_k$ being unchanged at the order considered),
\begin{equation}
\begin{split}
\partial_t \tilde{\lambda}_k ={}& -\epsilon\tilde{\lambda}_k
+4v_d\tilde{\lambda}_k\left(5\tilde{\lambda}_k-6\tilde{\Delta}_k+\frac{\epsilon_\tau}{8}\tilde{W}_k\right), \\
\partial_t \tilde{W}_k ={}& (2-\epsilon-\epsilon_\tau)\tilde{W}_k
+v_d\tilde{W}_k\left(\tilde{W}_k-20\tilde{\Delta}_k+\frac{\epsilon+\epsilon_\tau }{4}\tilde{W}_k-4\tilde{W}_k\tilde{\lambda}_k\tilde{\rho}_{0,k}\right). 
\label{eq:double_corrected}
\end{split}
\end{equation}

With these new flow equations, we find that the corresponding SPH fixed point  has $\twfp$ negative for $\epsilon,\epsilon_\tau\ll 1$, and becomes complex at $\epsilon_{\tau,2}=\frac{1}{6} \left(8-2 \sqrt{10}\right)+\mathcal{O}(\epsilon)\simeq 0.28$, with $\twfp\big|_{\epsilon_{\tau,2}}=\frac{1}{2} \left(\sqrt{10}-4\right)/v_d+\mathcal{O}(\epsilon)\simeq-0.42/v_d$. Thus the SPH fixed point never becomes physical in the double-$\epsilon$ expansion once the non-perturbative nature of $\tilde{W}_k$ is taken into account. Although the fixed-point collision occurs at a finite value of $\epsilon_\tau$, where the expansion is no longer strictly controlled, it shows that retaining the additional terms required by the revised power counting qualitatively modifies the fixed-point structure.

This is confirmed by solving the fixed-point equations numerically without expanding in $\epsilon$ or $\epsilon_\tau$. For $\epsilon=0$, the SPH fixed point has $\tilde W_\star<0$ throughout the interval $0\leq\epsilon_\tau\leq1$. It has four relevant directions below $\epsilon_\tau\simeq0.811$ and three above it, with one particle-hole-odd eigenvalue crossing zero at this value. The EPH fixed point has two relevant directions throughout the same interval, including one in the particle-hole-odd sector. We therefore find no realization of the SPH scenario within this truncation. While this does not exclude a statistically particle-hole symmetric critical fixed point beyond our truncation, it shows that the original double-$\epsilon$ expansion does not provide a self-consistent route to such a fixed point.

\section{Fixed-point structure at \texorpdfstring{$\epsilon_\tau=1$}{epsilon-tau = 1}}
\label{sec:non-perturbative}

We now solve the full NPRG fixed-point equations for the couplings in Eq.~\eqref{eq:dimensionless-physical} at $\epsilon_\tau=1$ for arbitrary spatial dimension $d$, without imposing statistical particle-hole symmetry. For $\epsilon_\tau=1$, the couplings $\mathbf{g}_{0,k}$ and $\mathbf{X}_{1,k}$ reduce to scalars, denoted by $g_{0,k}$ and $X_{1,k}$.

We compare two levels of approximation.
In approximation A, we set $ \tilde X_{1,k}=0=\tilde W_k$, while in approximation B we retain all the couplings. Note that approximation A does not define an invariant subspace of the RG flow, since $\tilde X_{1,k}$ and $\tilde W_k$ are generated for nonzero $\tilde g_{0,k}$ and $\tilde\Delta_k$. Approximation A should therefore be viewed as a simpler ansatz, whose robustness is tested by including these additional couplings in approximation B.

Solving the fixed-point equations at $\epsilon_\tau=1$, we find solutions with $\tilde g_{0,\star}\neq 0$ in both approximations A and B, which are candidates for the critical fixed point. To assess their robustness with respect to the regulator choice, we have considered both the $\theta$ regulator and the exponential regulator. We present the results obtained with the latter, for which we have optimized the regulator parameter, but note that the qualitative features remain similar to those of the $\theta$ regulator. The solutions appear for $d\gtrsim 2.5$ in approximation A and $d\gtrsim 2.0$ in approximation B, and persist up to arbitrarily large dimensions. Since particle-hole conjugation reverses the sign of $\tilde g_{0,\star}$ and, in approximation B, also that of $\tilde X_{1,\star}$, we find pairs of fixed-point solutions with flipped signs for these couplings. We consider only the solution with particle-like excitations ($\tilde g_{0,\star}>0$).

\begin{figure}[t]
  \centering
  \includegraphics[width=0.6\columnwidth]{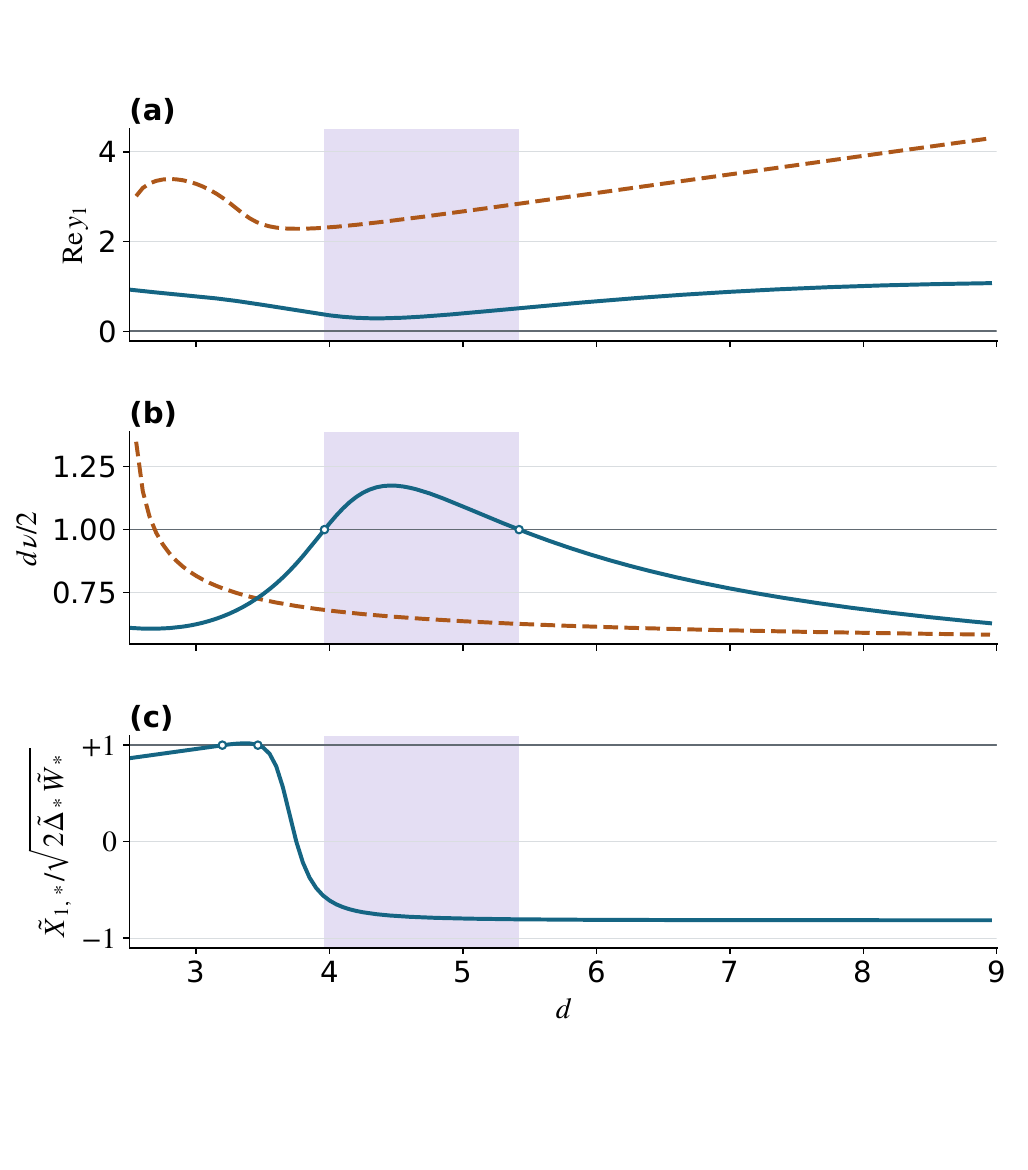}
  \caption{
Particle-hole asymmetric fixed point as a function of dimension in approximations A (dashed lines) and B (solid lines) at $\epsilon_\tau=1$.
(a) Real part of the least irrelevant eigenvalue $y_1$. In approximation A, \(y_1\) is real, whereas in approximation B it belongs to a complex-conjugate pair. (b) Ratio $d\nu/2$, which must be larger than or equal to unity according to the Chayes bound. (c) Disorder correlation coefficient $r_\star$ defined in Eq.~\eqref{eq:generic-fp-covariance} in approximation B for $\tilde g_{0,\star}>0$.
The shaded area indicates the range of dimensions where the fixed point in approximation B satisfies all three consistency conditions discussed in the text. We use the exponential regulator (see App.~\ref{app:sec_mom_freq}) with the regulator parameter fixed at its optimal value for $\nu$ at $d=4$ in each approximation ($\alpha_{\rm A}=13.8$, $\alpha_{\rm B}=4.85$). }
  \label{fig:generic-fp-tests}
\end{figure}

Both approximations therefore predict the existence of a particle-hole asymmetric fixed point for $d\geq3$.
We find in both cases a real negative (i.e. relevant) eigenvalue $y_t$, corresponding to the critical exponent $\nu=-1/y_t$.
We show in Fig.~\ref{fig:generic-fp-tests}(a) the leading correction-to-scaling eigenvalue $y_1$. In approximation A, $y_1$ is real, whereas in approximation B it belongs to a complex-conjugate pair of eigenvalues. In both cases, $\operatorname{Re}y_1>0$ throughout the range of dimensions investigated, so that the fixed point has a single relevant direction. We also find the so-called random-rod (EPH) fixed point \cite{Dorogovtsev1980,Boyanovsky1982}, characterized by $\tilde g_{0,\star}=\tilde X_{1,\star}=\tilde W_\star=0$. However, this fixed point has two relevant directions at lower dimensions and gains an additional one for $d\gtrsim5.8$. We therefore do not regard it as a candidate for the critical fixed point and do not discuss it further.

We now discuss the value of $\nu$ as a function of dimension. Assuming conventional finite-size scaling, the Chayes bound requires $\nu\ge 2/d$ for short-range quenched disorder in $d$ spatial dimensions, since the finite-size critical window, of width $L^{-1/\nu}$, must accommodate sample-to-sample fluctuations of the spatially averaged disorder $\propto L^{-d/2}$~\cite{ChayesEtAl1986}. The physical meaning of the bound can be understood from the Harris argument as presented by Vojta~\cite{Vojta2006}. For short-range quenched disorder, the local shift of the critical control parameter, averaged over a region of linear size $\xi$, fluctuates from one region to another by an amount of order $\xi^{-d/2}$. If $d\nu<2$, these fluctuations decrease more slowly than the global distance from criticality, $|r-r_c|\sim\xi^{-1/\nu}$, and eventually exceed it. At a clean fixed point, this signals the relevance of weak disorder. For the finite-disorder fixed point studied here, the Chayes bound $d\nu\geq 2$~\cite{ChayesEtAl1986} instead provides a consistency test: wherever $d\nu<2$, the projected exponent is too small to describe the finite-size rounding of the transition under conventional single-parameter scaling. Figure~\ref{fig:generic-fp-tests}(b) shows $d\nu/2$. In approximation A, this ratio drops below one near $d=2.69$ and remains below one for all larger $d$. In approximation B we find $\nu\simeq0.54$ at $d=3$, well below the bound $2/3$.  Note however that the fixed point satisfies the Chayes bound over the interval $3.96\lesssim d\lesssim5.42$.

The couplings $\Delta_k$, $X_{1,k}/2$, and $W_k/2$ in Eq.~\eqref{eq:ansatz} are the elements of the covariance matrix of the random couplings to $\rho-\rho_{0,k}$ and $\phi^*\partial_\tau\phi$. This matrix must be positive semidefinite, which requires $\Delta_k\geq 0$, $W_k\geq 0$, and $X_{1,k}^2\leq 2\Delta_k W_k$. Since $\tilde\Delta_\star$ and $\tilde W_\star$ are both positive at the fixed point of approximation B, the remaining condition can be written as
\begin{equation}
  |r_\star|\leq 1,\qquad
  r_\star=\frac{\tilde X_{1,\star}}
    {\sqrt{2\tilde\Delta_\star\tilde W_\star}} .
  \label{eq:generic-fp-covariance}
\end{equation}
The covariance condition is violated only in the narrow interval $3.20\lesssim d\lesssim3.47$, as shown in Fig. 3(c). In particular, it is satisfied at $d=3$, where $|r_\star|\simeq0.964$.

The shaded interval $3.96\lesssim d\lesssim5.42$ is the overlap in which the fixed-point solution within approximation B satisfies all three consistency conditions: a single relevant direction, the Chayes bound, and positive semidefinite covariance. The Chayes bound appears to be the most constraining of the three conditions determining both the lower and the upper bound of the interval. The results presented here were obtained with the exponential regulator, with $\alpha_{\rm A}=13.8$ and $\alpha_{\rm B}=4.85$, corresponding to the optimal values of the regulator parameter for the exponent $\nu$ at $d=4$ in each approximation. We have also optimized the regulator parameter separately for each dimension with respect to the exponent $\nu$, but found that this does not extend the range of dimensions over which the fixed-point solution in approximation B satisfies the Chayes bound.

\begin{figure}[t]
  \centering
  \includegraphics[width=0.6\columnwidth]{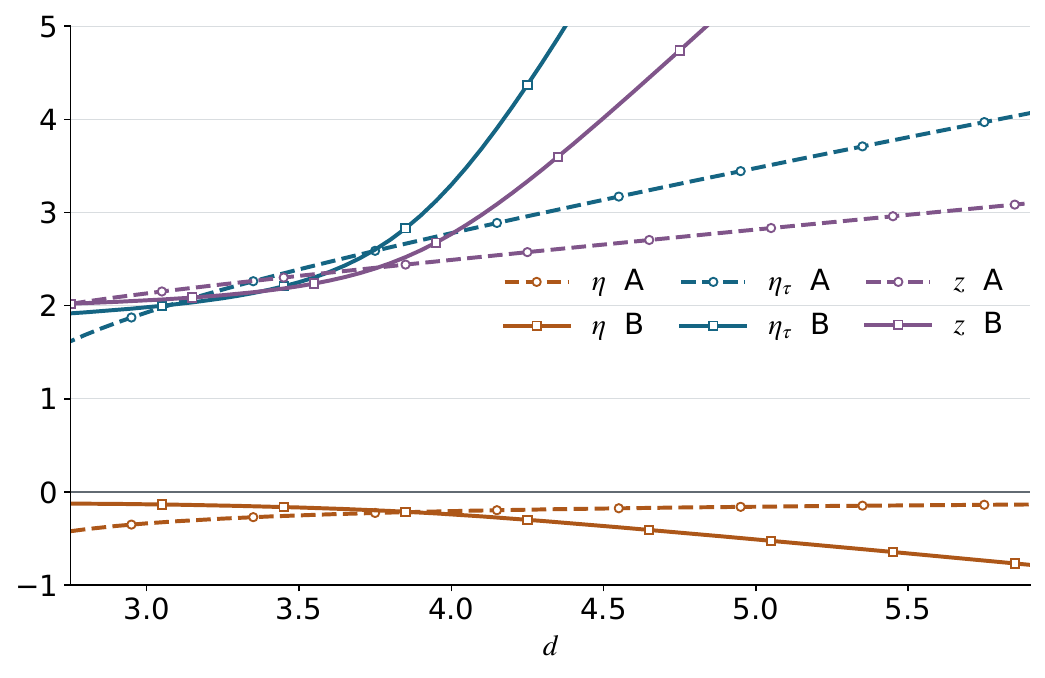}
  \caption{Anomalous dimensions $\eta$ and $\eta_\tau$ and dynamical exponent $z$ at the particle-hole asymmetric fixed point as a function of $d$ (and fixed $\epsilon_\tau=1$) using the two approximations A and B (see text).}
  \label{fig:exponents_d}
\end{figure}

The anomalous dimensions $\eta$ and $\eta_\tau$, as well as the dynamical exponent $z$ are shown in Fig.~\ref{fig:exponents_d}. In particular, we find that $\eta$ is negative, in agreement with numerical simulations, see e.g. \cite{AlvarezZuniga2015,Ng2015}.
Interestingly, both non-Gaussian fixed-point branches persist up to $d\to\infty$. Their large-$d$ behavior, however, depends strongly on the couplings retained.  In approximation A, the magnitude of the spatial anomalous dimension decreases with increasing $d$. In approximation B, by contrast, the leading large-$d$ fixed-point equations with the spatial exponential regulator yield anomalous dimensions and a dynamical exponent $z$ that scale linearly with $d$. This behavior can be verified directly from the flow equations. For the regulator used here, we obtain $\eta/d\simeq -0.42$ and $z/d\simeq 2.22$. The same solution gives $d\nu\to 0.70$ and $|r_\star|\to 0.83$, showing that only the violation of the Chayes criterion persists in the large-$d$ limit of approximation B.

\section{Conclusion}
\label{sec:conclusion}
We have revisited the double-$\epsilon$ scenario for statistical particle-hole symmetry restoration at the superfluid--Bose-glass transition using the NPRG. Our flow equations recover the perturbative results of Weichman and collaborators, but reveal an inconsistency in the underlying expansion. In particular, the fixed point associated with statistical particle-hole symmetry requires a coupling $\tilde W_\star$ that is not perturbatively small. 
Solving the full NPRG fixed-point equations, we instead find that $\tilde W_\star$ remains negative throughout the range of $\epsilon_\tau$ considered. In neither case is the proposed symmetry-restoration scenario realized.

We have also investigated the fixed-point structure directly at $\epsilon_\tau=1$, without resorting to a dimensional expansion. Both approximations considered admit particle-hole asymmetric fixed points, but their properties depend on the couplings retained. In particular, at $d=3$, both fixed points have a single relevant direction but violate the Chayes bound. In approximation B, the bound is recovered for $3.96\lesssim d\lesssim5.42$. We therefore find no consistent candidate for the critical fixed point in three dimensions within the present approximations.

These results do not exclude the existence of a critical fixed point beyond our truncation. In particular, a more complete treatment of the field dependence of the disorder cumulants may be necessary to capture the critical behavior of the transition. Nevertheless, our analysis shows that the existing double-$\epsilon$ construction does not provide a self-consistent route to statistical particle-hole symmetry restoration, and that the inclusion of additional disorder vertices can qualitatively change the fixed-point structure.

In one-dimensional disordered bosons, NPRG calculations show that the disorder cumulant develops a cusp, rounded at finite RG scale by a quantum boundary layer associated with rare low-energy excitations \cite{Dupuis2019,Dupuis2020}. Such a nonanalytic field dependence cannot be captured by a finite-order expansion of the disorder cumulant. Whether similar functional structures play a role at the superfluid–-Bose-glass transition in higher dimensions remains an open question.

\acknowledgments
We thank Nicolas Dupuis and Marco Tarzia for many discussions on this topic over the years, Nicolas Dupuis for feedback on an earlier version of the manuscript, and Peter Weichman for discussions about his work.
A.R. and I.B. are supported by the project HRZZ-IP-10-2022-9423. I.B. acknowledges support from the project “Implementation of cutting-edge research and its application as part of the Scientific Center of Excellence for Quantum and Complex Systems, and Representations of Lie Algebras”, Grant No. PK.1.1.10.0004, co-financed by the European Union through the European Regional Development Fund - Competitiveness and Cohesion Programme 2021-2027, and the support of the INFaR and FrustKor projects financed by the EU through the National Recovery and Resilience Plan (NRRP) 2021-2026 and the KaCIF project, co-financed by the Croatian Government and the European Union through the European Regional Development Fund---Competitiveness and Cohesion Operational Program (Grant No. KK.01.1.1.02.0012). A.R. has benefited from the financial support of the Grants No. ANR-24-CE30-6695 FUSIoN, ANR-24-CE47-4949 UniQ-RingS, ANR-23-PETQ-0001 Dyn1D as part of the France 2030 program, and LabEx CEMPI (Grant No. ANR-11-LABX-0007-01).

\appendix

\section{NPRG flow equations}
\label{app:db-flows}

\subsection{NPRG and free-copy expansion}
\label{app:formalism}

Following the approach of Tarjus and Tissier~\cite{Tarjus2008}, we derive the flow equations for the one- and two-copy effective actions introduced in Eq.~\eqref{eq:copyexpansiongamma}. In the presence of the infrared regulator $\Delta S_k$ introduced in Sec.~\ref{sec:model}, the scale-dependent effective action is defined by the modified Legendre transform
\begin{equation}
\Gamma_k[\{\phi_\alpha\}]=-\ln\mathcal Z_k[\{J_\alpha\}]+\sum_\alpha\int_{x\tau}\left(J_\alpha^*\phi_\alpha+\mathrm{c.c.}\right)-\Delta S_k[\{\phi_\alpha\}],
\end{equation}
and satisfies the exact Wetterich equation
\begin{equation}
\partial_t\Gamma_k[\{\phi_\alpha\}]=-\frac12\mathrm{Tr}\left\{\partial_t R_k\,G_k[\{\phi_\alpha\}]\right\},
\label{eq:wetterich}
\end{equation}
where
\begin{equation}
G_k[\{\phi_\alpha\}]=-\left(\Gamma_k^{(2)}[\{\phi_\alpha\}]+R_k\right)^{-1}
\end{equation}
is the full multicopy Matsubara Green function or propagator, and the two-point vertex function $\Gamma^{(2)}_k$ is a matrix with elements
\begin{equation}
    \Gamma^{(2)}_{i\alpha,j\beta k}[(\mathbf{x},\mathbf{\tau}),(\mathbf{x}',\mathbf{\tau}');\{\phi_\alpha\}]=\frac{\delta^2\Gamma_k}{\delta \phi_{i,\alpha}(\mathbf{x},\mathbf{\tau})\delta \phi_{j,\beta}(\mathbf{x}',\mathbf{\tau}')}.
\end{equation}
We use the real-field representation $\phi_\alpha=(\phi_{1,\alpha}+i\phi_{2,\alpha})/\sqrt{2}$, and the trace runs over momenta, frequencies, field components and copy indices. The regulator is chosen diagonal in copy space, $R_{k,\alpha\beta}=\delta_{\alpha\beta}R_k$. Since the sources $J_\alpha$ are distinct, the inversion of $\Gamma_k^{(2)}+R_k$ must in principle be performed for arbitrary configurations of the $n$ fields $\phi_\alpha$. This is achieved by expanding the propagator in increasing numbers of free copy sums~\cite{Tarjus2008,Dupuis2020}. We first decompose the two-point vertex $\Gamma_k^{(2)}$
and the propagator $G_k$ into one- and two-copy contributions,
\begin{align}
\Gamma_{k,\alpha\beta}^{(2)}&=\delta_{\alpha\beta}\hat\Gamma_{k,\alpha}^{(2)}+\check\Gamma_{k,\alpha\beta}^{(2)},\\
G_{k,\alpha\beta}&=\delta_{\alpha\beta}\hat G_{k,\alpha}+\check G_{k,\alpha\beta},
\end{align}
where, using the free-copy expansion of the effective action,
\begin{align}
\hat\Gamma_{k,\alpha}^{(2)}&=\Gamma_{1,k}^{(2)}[\phi_\alpha]-\sum_\gamma\Gamma_{2,k}^{(20)}[\phi_\alpha,\phi_\gamma]+\cdots,\\
\check\Gamma_{k,\alpha\beta}^{(2)}&=-\Gamma_{2,k}^{(11)}[\phi_\alpha,\phi_\beta]+\cdots.
\end{align}
The superscripts denote the number of functional derivatives with respect to each field argument. Similarly, we expand
\begin{align}
\hat G_{k,\alpha}&=\hat G_k^{[0]}[\phi_\alpha]+\sum_\gamma\hat G_k^{[1]}[\phi_\alpha|\phi_\gamma]+\cdots,\\
\check G_{k,\alpha\beta}&=\check G_k^{[0]}[\phi_\alpha,\phi_\beta]+\sum_\gamma\check G_k^{[1]}[\phi_\alpha,\phi_\beta|\phi_\gamma]+\cdots,
\end{align}
where the superscript $[p]$ denotes the number of free copy sums. At zeroth order, we obtain
\begin{align}
\hat G_k^{[0]}[\phi_\alpha]&=-P_k[\phi_\alpha],\\
\check G_k^{[0]}[\phi_\alpha,\phi_\beta]&=-P_k[\phi_\alpha]\,\Gamma_{2,k}^{(11)}[\phi_\alpha,\phi_\beta]\,P_k[\phi_\beta],
\end{align}
with the one-copy propagator
\begin{equation}
P_k[\phi_\alpha]=\left(\Gamma_{1,k}^{(2)}[\phi_\alpha]+R_k\right)^{-1}.
\end{equation}
In uniform and time-independent fields, $\hat G_k^{[0]}$ and $\check G_k^{[0]}$ coincide at $k=0$ with the disorder-averaged connected and disconnected propagators, respectively. Since the disorder is static, the disconnected propagator is nonzero only at zero frequency (for a discussion, see, e.g., \cite[Sec. III C]{Balog2026ActivatedDynamics}). Inserting these expansions into Eq.~\eqref{eq:wetterich} and identifying terms with the same number of free copy sums, we obtain the flow equations, see also Fig.~\ref{fig:diagrams},
\begin{widetext}
\begin{align}
\partial_t\Gamma_{1,k}[\phi_\alpha]={}&\frac12\mathrm{Tr}\left\{\partial_t R_k\,P_k[\phi_\alpha]\right\}-\frac12\tilde\partial_t\mathrm{Tr}\left\{P_k[\phi_\alpha]\,\Gamma_{2,k}^{(1,1)}[\phi_\alpha,\phi_\alpha]\right\},\label{eq:flow_Gamma1}\\
\partial_t\Gamma_{2,k}[\phi_\alpha,\phi_\beta]={}&\frac12\tilde\partial_t\mathrm{Tr}\Big\{P_k[\phi_\alpha]\,\Gamma_{2,k}^{(2,0)}[\phi_\alpha,\phi_\beta]\nonumber\\
&\quad+P_k[\phi_\alpha]\,\Gamma_{2,k}^{(2,0)}[\phi_\alpha,\phi_\beta]\,P_k[\phi_\alpha]\,\Gamma_{2,k}^{(1,1)}[\phi_\alpha,\phi_\alpha]\nonumber\\
&\quad+\frac12 P_k[\phi_\alpha]\,\Gamma_{2,k}^{(1,1)}[\phi_\alpha,\phi_\beta]\,P_k[\phi_\beta]\,\Gamma_{2,k}^{(1,1)}[\phi_\beta,\phi_\alpha]+\mathrm{perm}(\alpha,\beta)\Big\},
\label{eq:flow_Gamma2}
\end{align}
\end{widetext}
where $\tilde\partial_t=(\partial_tR_k)\partial_{R_k}$ acts only on the regulator dependence and $\mathrm{perm}(\alpha,\beta)$ denotes the terms obtained by exchanging $\alpha$ and $\beta$. The flow equation for $\Gamma_{1,k}$ is exact, whereas that for $\Gamma_{2,k}$ has been obtained by neglecting the third cumulant $\Gamma_{3,k}$. More generally, the flow of the $p$-copy effective action involves the $1$-copy through $(p+1)$-copy effective actions, yielding an infinite hierarchy of coupled flow equations. These equations naturally separate flows of different cumulants, and one does not need to take the $n\to0$ limit. 
The flow equations for the running couplings are obtained by projecting Eqs.~\eqref{eq:flow_Gamma1} and~\eqref{eq:flow_Gamma2} onto the ansatz given in Eq.~\eqref{eq:ansatz}. For uniform and time-independent fields, the $U(1)$ symmetry of the one-copy effective action allows us to decompose the one-copy propagator as
\begin{equation}
P_{ij,k}(\mathbf q,i\bomega;\phi_\alpha)=\frac{\phi_{i,\alpha}\phi_{j,\alpha}}{2\rho_\alpha}P_{LL,k}+\left(\delta_{ij}-\frac{\phi_{i,\alpha}\phi_{j,\alpha}}{2\rho_\alpha}\right)P_{TT,k}+\epsilon_{ij}P_{LT,k},
\label{eq:propagator_decomposition}
\end{equation}
where $\epsilon_{ij}$ is the antisymmetric tensor with $\epsilon_{12}=1$, and $P_{LL,k}$, $P_{TT,k}$ and $P_{LT,k}$ are the longitudinal, transverse and mixed components of the propagator, respectively, which depend on the field $\phi_\alpha$ only through the $U(1)$ invariant $\rho_\alpha=|\phi_\alpha|^2$. The one-copy two-point vertex $\Gamma_{1,k}^{(2)}$ admits the same decomposition as in Eq.~\eqref{eq:propagator_decomposition}, with longitudinal, transverse and mixed components given, within the ansatz~\eqref{eq:ansatz}, by
\begin{align}
\Gamma_{LL,k}
&=Z_{x,k}\mathbf q^2+Z_{\tau,k}\bomega^2
+U_k'(\rho_\alpha)+2\rho_\alpha U_k''(\rho_\alpha),
\label{eq:Gamma_LL}\\
\Gamma_{TT,k}
&=Z_{x,k}\mathbf q^2+Z_{\tau,k}\bomega^2
+U_k'(\rho_\alpha),
\label{eq:Gamma_TT}\\
\Gamma_{LT,k}
&=\mathbf g_{0,k}\cdot\bomega.
\label{eq:Gamma_LT}
\end{align}
The corresponding components of the propagator read
\begin{align}
P_{LL,k}&=\frac{\Gamma_{TT,k}+R_k}{D_k},\\
P_{TT,k}&=\frac{\Gamma_{LL,k}+R_k}{D_k},\\
P_{LT,k}&=-\frac{\Gamma_{LT,k}}{D_k},
\label{eq:propagator_components}
\end{align}
where
\begin{equation}
D_k=(\Gamma_{LL,k}+R_k)(\Gamma_{TT,k}+R_k)+\Gamma_{LT,k}^2
\label{eq:propagator_determinant}
\end{equation}
is the determinant of the regulated one-copy two-point vertex, $D_k=\det\big(\Gamma_{1,k}^{(2)}+R_k\big)$. For later convenience, we define the static longitudinal and transverse propagators evaluated at the minimum of the effective potential, respectively
\begin{align}
G_L(\mathbf q)&\equiv
P_{LL,k}(\mathbf q,0;\rho_{0,k})
=\frac{1}{Z_{x,k}\mathbf q^2+R_k+2\lambda_k\rho_{0,k}},\\
G_T(\mathbf q)&\equiv
P_{TT,k}(\mathbf q,0;\rho_{0,k})
=\frac{1}{Z_{x,k}\mathbf q^2+R_k}.
\label{eq:static_propagators}
\end{align}
The longitudinal and transverse components are even in frequency, whereas the mixed components $\Gamma_{LT,k}$ and $P_{LT,k}$ are odd and vanish when the one-copy effective action is particle-hole symmetric. The invariance of the two-copy effective action under independent time translations of each copy implies that frequency is conserved separately within each copy, whereas momentum is conserved globally. Consequently, for uniform and time-independent fields, the two-copy vertex $\Gamma_{2,k}^{(1,1)}$ is nonzero only when both external frequencies vanish and, within the ansatz~\eqref{eq:ansatz}, reads
\begin{equation}
\Gamma_{2,ij,k}^{(1,1)}(\mathbf q,i\bomega;\mathbf q',i\bomega';\phi_\alpha,\phi_\beta)=\delta(\mathbf q+\mathbf q')\delta(\bomega)\delta(\bomega')\Delta_k\phi_{i,\alpha}\phi_{j,\beta},
\label{eq:vertex_11}
\end{equation}
where the frequency delta functions result from the independent integrations over $\btau$ and $\btau'$ in $\Gamma_{2,k}$. The terms proportional to $W_k$ and $\mathbf X_{1,k}$ do not contribute to this vertex. Since $P_{LT,k}$ vanishes at zero frequency, only the longitudinal component of the two-copy propagator is nonzero. The flow equations for $U_k$ and $V_k$ are obtained by evaluating Eqs.~\eqref{eq:flow_Gamma1} and~\eqref{eq:flow_Gamma2} in uniform and time-independent fields,
\begin{align}
\partial_t U_k(\rho_\alpha)
&=\frac{1}{L^d\beta^{\epsilon_\tau}}
\partial_t\Gamma_{1,k}[\phi_\alpha]
\Big|_{\phi_\alpha=\mathrm{const.}},\\
\partial_t V_k(\rho_\alpha,\rho_\beta)
&=\frac{1}{L^d\beta^{2\epsilon_\tau}}
\partial_t\Gamma_{2,k}[\phi_\alpha,\phi_\beta]
\Big|_{\phi_\alpha,\phi_\beta=\mathrm{const.}}.
\end{align}
Introducing the notation $V_{k,\alpha\beta}^{(m,n)}=\partial_{\rho_\alpha}^m\partial_{\rho_\beta}^n V_k(\rho_\alpha,\rho_\beta)$ and omitting the momentum and frequency arguments of the propagators, we obtain
\begin{widetext}
\begin{align}
\partial_t U_k(\rho_\alpha)
={}&\frac12\int_{\mathbf q,\bomega}\partial_t R_k
\left[P_{LL,k}(\rho_\alpha)+P_{TT,k}(\rho_\alpha)\right]
-\rho_\alpha V_{\alpha\alpha,k}^{(1,1)}
\tilde\partial_t\int_{\mathbf q}
P_{LL,k}(\rho_\alpha)\Big|_{\bomega=0},
\label{eq:flow_U}\\
\partial_t V_k(\rho_\alpha,\rho_\beta)
={}&\frac12\left(V_{\alpha\beta,k}^{(1,0)}
+2\rho_\alpha V_{\alpha\beta,k}^{(2,0)}\right)
\tilde\partial_t\int_{\mathbf q,\bomega}
P_{LL,k}(\rho_\alpha)
+\frac12 V_{\alpha\beta,k}^{(1,0)}
\tilde\partial_t\int_{\mathbf q,\bomega}
P_{TT,k}(\rho_\alpha)
\nonumber\\
&+\rho_\alpha V_{\alpha\alpha,k}^{(1,1)}
\left(V_{\alpha\beta,k}^{(1,0)}
+2\rho_\alpha V_{\alpha\beta,k}^{(2,0)}\right)
\tilde\partial_t\int_{\mathbf q}
P_{LL,k}(\rho_\alpha)^2\Big|_{\bomega=0}
\nonumber\\
&+\rho_\alpha\rho_\beta
\left(V_{\alpha\beta,k}^{(1,1)}\right)^2
\tilde\partial_t\int_{\mathbf q}
P_{LL,k}(\rho_\alpha)P_{LL,k}(\rho_\beta)
\Big|_{\bomega=0}-\frac{1}{2}\mathbf{X}_k(\rho_\beta)\cdot\tilde{\partial}_t
\int_{\mathbf q,\bomega}\bomega P_{LT,k}(\rho_\alpha)
+\mathrm{perm}(\alpha,\beta).
\label{eq:flow_V}
\end{align}
\end{widetext}
The first term in the flow of $U_k$ is the usual contribution of the clean system, while the second arises from the disorder and involves no Matsubara frequency integral. In both equations, the terms involving $\Gamma_{2,k}^{(1,1)}$ contain only zero-frequency propagators, as a consequence of frequency conservation within each copy. The flows of $\lambda_k$ and $\Delta_k$ are obtained by expanding the flow equations for $U_k$ and $V_k$ in powers of the field invariants about $\rho_{0,k}$, and identifying the corresponding coefficients. The flows of the kinetic coefficients are obtained by projecting the flow of the one-copy two-point vertex onto its momentum and frequency dependence,
\begin{align}
\partial_t Z_{x,k}&=\partial_{\mathbf p^2}\partial_t\Gamma_{TT,k}\big|_0,\\
\partial_t Z_{\tau,k}&=\partial_{\bomega^2}\partial_t\Gamma_{TT,k}\big|_0,\\
\partial_t\mathbf g_{0,k}&=\nabla_{\bomega}\partial_t\Gamma_{LT,k}\big|_0,
\label{eq:projection_kinetic}
\end{align}
where $\big|_0$ denotes the evaluation at vanishing external momenta and frequencies and at $\rho_\alpha=\rho_{0,k}$. We extract the flows of $\mathbf X_{1,k}$ and $W_k$ from $\Gamma_{2,k}^{(2,1)}$ and $\Gamma_{2,k}^{(2,2)}$, respectively. Within the ansatz~\eqref{eq:ansatz}, these read
\begin{align}
\Gamma_{2,ijl,k}^{(2,1)}(i\bomega)={}&\frac{\mathbf X_{1,k}}{2}\cdot\epsilon_{ij}\bomega\,\phi_{l,\beta}+\Delta_k\delta_{ij}\phi_{l,\beta},
\label{eq:vertex_21}\\
\Gamma_{2,ijlm,k}^{(2,2)}(i\bomega,i\bomega')={}&\Delta_k\delta_{ij}\delta_{lm}+ \frac{\mathbf{X}_{1,k}}{2}\cdot\left(\epsilon_{ij}\delta_{lm}\bomega+\delta_{ij}\epsilon_{lm}\bomega'\right)+\frac{W_k}{2}\epsilon_{ij}\epsilon_{lm}\bomega\cdot\bomega',
\label{eq:vertex_22}
\end{align}
where the indices $i,j$ refer to copy $\alpha$, with external frequencies $(\bomega,-\bomega)$, and $l,m$ to copy $\beta$, with external frequencies $(\bomega',-\bomega')$. Frequency conservation within each copy sets the frequency of the single leg $l$ of $\Gamma_{2,k}^{(2,1)}$ to zero, and momentum- and frequency-conserving delta functions are omitted. In the uniform field $\phi_{l,\beta}=\sqrt{2\rho_\beta}\,\delta_{l1}$, the projections read
\begin{equation}
\begin{split}
\partial_t\mathbf X_{1,k}&=\frac{2}{\sqrt{2\rho_{0,k}}}\,\nabla_{\bomega}\partial_t\Gamma_{2,121,k}^{(2,1)}\big|_0,\\
\partial_t W_k&=\frac{2}{\epsilon_\tau}\nabla_{\bomega}\cdot\nabla_{\bomega'}\partial_t\Gamma_{2,1212,k}^{(2,2)}\big|_0,    
\end{split}
\label{eq:projection_derivative_disorder}
\end{equation}
where $\big|_0$ denotes the evaluation at vanishing external momenta and frequencies and at $\rho_\alpha=\rho_\beta=\rho_{0,k}$.

\begin{figure}[t]
\centering
\includegraphics[width=0.9\columnwidth]{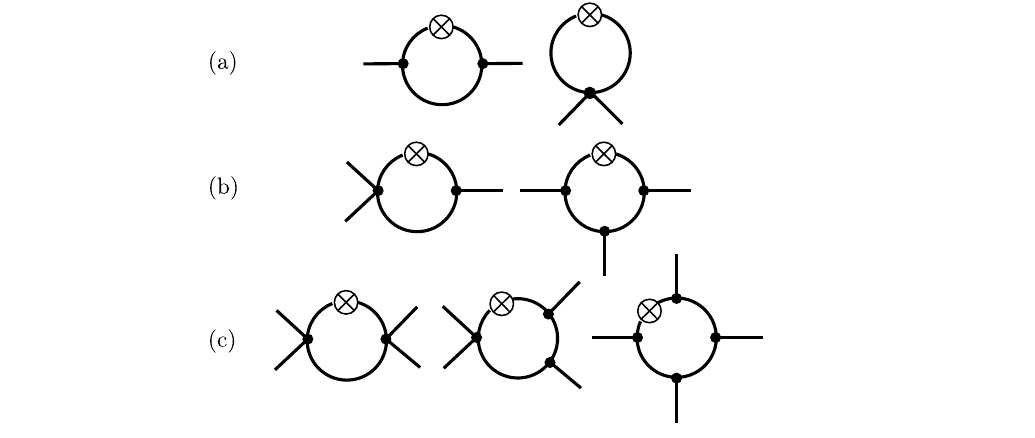}
\caption{Diagrams contributing to the flows of (a) the kinetic coefficients, (b) $\mathbf X_{1,k}$ and (c) $W_k$, obtained from the flows of $\Gamma_k^{(2)}$, $\Gamma_k^{(3)}$ and $\Gamma_k^{(4)}$, respectively. The flow of $Z_{x,k}$ involves only the left diagram of (a). Thick lines represent the full multicopy propagator $G_k$, black dots with three and four legs represent the vertices $\Gamma_k^{(3)}$ and $\Gamma_k^{(4)}$, respectively, and crossed circles denote insertions of $\partial_t R_k$. External legs are labeled by their copy index, and permutations of the external legs are not shown.}
\label{fig:multicopy_diagrams}
\end{figure}

In practice, successive functional derivatives of the flow equations for $\Gamma_{1,k}$ and $\Gamma_{2,k}$ generate a large number of diagrams and their copy permutations. We therefore work directly with the full multicopy effective action $\Gamma_k$, obtain the vertex flow equations by differentiating the Wetterich equation~\eqref{eq:wetterich}, and extract the flows of the various couplings by counting the number of free copy sums in each contribution. To this end, we introduce the collective index $I=(i,\alpha,\mathbf x,\btau)$, which combines the field component, copy index and space-time coordinates, and define
\begin{equation}
\Gamma_{I_1\cdots I_m, k}^{(m)} =\frac{\delta^m\Gamma_k}{\delta\phi_{I_1}\cdots\delta\phi_{I_m}}.
\end{equation}
Repeated collective indices imply summation over field components and copy indices and integration over space-time coordinates. For instance, the flow of the two-point vertex reads
\begin{align}
\partial_t\Gamma_{IJ,k}^{(2)}=-\frac12\mathrm{Tr}\Big\{\partial_tR_k\big[&G_k\Gamma_{IJ,k}^{(4)}G_k+G_k\Gamma_{I,k}^{(3)}G_k\Gamma_{J,k}^{(3)}G_k+G_k\Gamma_{J,k}^{(3)}G_k\Gamma_{I,k}^{(3)}G_k\big]\Big\},
\label{eq:flow_multicopy_Gamma2}
\end{align}
where $\Gamma_{k,I}^{(3)}$ and $\Gamma_{k,IJ}^{(4)}$ are matrices in the space of the internal collective indices. The resulting diagrams have the same structure as in the clean system, but the internal lines represent the full multicopy propagator $G_k$ and the vertices are the functional derivatives of the full effective action $\Gamma_k$. By expanding these propagators and vertices in free copy sums, we extract the flows of $\Gamma_{1,k}^{(2)}$, $\Gamma_{2,k}^{(2,1)}$ and $\Gamma_{2,k}^{(2,2)}$ from those of $\Gamma_k^{(2)}$, $\Gamma_k^{(3)}$ and $\Gamma_k^{(4)}$, respectively. This procedure is equivalent to taking functional derivatives of Eqs.~\eqref{eq:flow_Gamma1} and~\eqref{eq:flow_Gamma2}, but considerably reduces the number of diagrams to be evaluated. Within the ansatz~\eqref{eq:ansatz}, the vertices $\Gamma_k^{(m)}$ with $m\geq5$ vanish, and the momentum and frequency projections in Eqs.~\eqref{eq:projection_kinetic} and~\eqref{eq:projection_derivative_disorder} further reduce the number of contributing diagrams. The diagrams contributing to the flows of the kinetic coefficients and of the derivative disorder couplings are shown in Fig.~\ref{fig:multicopy_diagrams}. In particular, the frequency integrals in the flow of $W_k$ arise solely from the diagram with one $\Gamma_k^{(4)}$ and two $\Gamma_k^{(3)}$ vertices, which generates a contribution linear in $W_k$, proportional to $\lambda_k^2\rho_{0,k}$, whereas the diagram with four $\Gamma_k^{(3)}$ vertices yields only static terms quadratic in the disorder couplings.

\subsection{Truncation of the effective average action}

We give the zero-temperature flows for one imaginary-time dimension ($\epsilon_\tau=1$) and arbitrary spatial dimension $d$. For $\epsilon_\tau=1$, the couplings $\mathbf{g}_0$ and $\mathbf{X}_1$ reduce to scalars, which we denote by $g_0$ and $X_1$. We use $t=\ln(k/\Lambda)$ and suppress the index $k$ in the running couplings to simplify the notation. The one-copy potential is represented as $U(\rho)=\lambda(\rho-\rho_0)^2/2$. In the second cumulant we retain $V(\rho_\alpha,\rho_\beta)=\Delta(\rho_\alpha-\rho_0)(\rho_\beta-\rho_0)$, $X(\rho)=X_1(\rho-\rho_0)$ and a constant $W$. All vertices are evaluated at uniform fields with $\rho_\alpha=\rho_\beta=\rho_0$. In particular, the flow of $\rho_0$ follows by differentiating $U'(\rho_0)\equiv\partial_\rho U(\rho_0)=0$ with respect to $t$.

\subsection{Momentum and frequency integrals}
\label{app:sec_mom_freq}

We use two families of spatial regulators of the form $R_k(y)=Z_{x,k}k^2r(y)$, with $y=|\mathbf q|^2/k^2$.  Their shapes are
\begin{equation}
 r_\theta(y)=(1-y)\theta(1-y),\qquad
 r_{\rm exp}(y)=\alpha e^{-y}.
\end{equation}

We have chosen not to regulate frequencies. This allows for preserving causality in vacuum diagrams, see e.g.  \cite{DuclutDelamotte2017}, and has the additional advantage of allowing analytic evaluation of the Matsubara sums and integrals.

The integral over momentum  reads
\begin{align}
 \int_{\mathbf q} F(y)
 &=2v_d k^d\int_0^\infty dy\,y^{d/2-1}F(y),
 \label{eq:db-measure}\\
 v_d^{-1}&=2^{d+1}\pi^{d/2}\Gamma(d/2).
 \nonumber
\end{align}
If $R_k(y)=Z_x k^2 r(y)$, then 

\begin{equation}
    \partial_t R_k=Z_xk^2[(2-\eta)r(y)-2y\,r'(y)], 
\end{equation}
where $\eta=-\partial_t\ln Z_x$, and $r'(y)=dr/dy$ (similarly $R_k'=dR_k/dy$).

Evaluated at the minimum of the effective potential, i.e., $\rho\equiv\rho_0$, let $G^{-1}_T$ and $G^{-1}_L$ denote the static (zero-frequency) transverse and longitudinal inverse propagators following the definitions in Eqs.~\eqref{eq:Gamma_LL} to \eqref{eq:Gamma_LT}. We can then write
\begin{equation}
 m=\lambda\rho_0,\qquad G^{-1}_T=Z_x k^2y+R_k,\qquad G^{-1}_L=G^{-1}_T+2m .
 \label{eq:db-static-propagators}
\end{equation}
The particle-hole symmetry-breaking term $g_0$ in frequency mixes the two components. The determinant of the regulated inverse propagator is
\begin{align}
 D(\omega^2)&=(G^{-1}_T+Z_\tau \omega^2)(G^{-1}_L+Z_\tau \omega^2)+g_0^2 \omega^2
 \nonumber\\
 &=A \omega^4+B \omega^2+C,\label{eq:db-determinant}\\
 A&=Z_\tau^2,\quad B=Z_\tau(G^{-1}_T+G^{-1}_L)+g_0^2,\quad C=G^{-1}_TG^{-1}_L .
 \nonumber
\end{align}
Since the regulator depends only on spatial momentum, the integrals over frequency can be performed analytically. Define (odd powers of the frequency in the numerator vanish by symmetry)
\begin{equation}
 M_{n,m}=\int_{-\infty}^\infty\frac{d\omega}{2\pi}
 \frac{\omega^{2m}}{D(\omega^2)^n}.
 \label{eq:db-moments}
\end{equation}
Those needed below can be obtained from
\begin{align}
 M_{1,0}
 &=\int_{-\infty}^\infty\frac{d\omega}{2\pi}
   \frac{1}{A\omega^4+B\omega^2+C}
 \nonumber\\
 &=\frac{1}{2\sqrt C\,\sqrt{B+2\sqrt{AC}}}
 \equiv I(A,B,C).
 \label{eq:db-master}
\end{align}
For nonnegative integers $i,j,\ell$ with $i+j+\ell=n-1$,
\begin{equation}
 M_{n,2i+j}
 =\frac{(-1)^{n-1}}{(n-1)!}\,
    \partial_A^i\partial_B^j\partial_C^\ell I(A,B,C),
 \label{eq:db-all-moments}
\end{equation}
where $A,B,C$ are differentiated as independent variables.

\subsection{Flows of the running couplings}

For each dimensionful coupling $c$ we write
\begin{equation}
 \partial_t c=\int_{\mathbf q}{\mathcal F}_c.
 \label{eq:db-flow}
\end{equation}
The frequency integrals in $\mathcal F_c$ are expressed in terms of $M_{n,m}$. The remaining terms involve only propagators at zero frequency, owing to the conservation of frequency for each copy in the disorder vertices. The momentum integration in both cases is defined in Eq.~\eqref{eq:db-measure}.

Flows of the minimum of the potential $\rho_0$ and the quartic coupling $\lambda$ read
\begin{align}
 \mathcal F_{\rho_0}
&=2\partial_t R_k\Big\{[G_T^{-1}(G_T^{-1}+m)+m^2]M_{2,0}
 +[Z_\tau(2G_T^{-1}+m)-g_0^2]M_{2,1}
 +Z_\tau^2 M_{2,2}\Big\}
 \nonumber\\
 &\quad-\partial_t R_k G_L^2\frac{\Delta}{\lambda}(1-6mG_L),
 \label{eq:db-rho}\\[3pt]
 \mathcal F_\lambda
 &=-2\lambda^2\partial_t R_k\Big\{(15G_T^{-1}+11m)M_{2,0}
 +15Z_\tau M_{2,1}\Big\}
 \nonumber\\
 &\quad+8\lambda^2\partial_t R_k\Big\{
 (G_T^{-1}+m)^2(5G_T^{-1}+m)M_{3,0}
 \nonumber\\
 &\qquad+(G_T^{-1}+m)
 [Z_\tau(15G_T^{-1}+7m)+g_0^2]M_{3,1}
 \nonumber\\
 &\qquad+Z_\tau[Z_\tau(15G_T^{-1}+11m)+g_0^2]M_{3,2}
 \nonumber\\
 &\qquad+5Z_\tau^3 M_{3,3}\Big\}
 +6G_L^3\Delta\lambda\partial_t R_k(9mG_L-2).
 \label{eq:db-lambda}
\end{align}
For the field renormalization $Z_x$ with $dG_T^{-1}/dy=Z_x k^2[1+r'(y)]$, we obtain
\begin{align}
 \mathcal F_{Z_x}
 &=\frac{8ym}{d k^2}\frac{dG_T^{-1}}{dy}\bigg\{
 \lambda(\partial_t R_k)' M_{2,0}
-2\lambda\frac{dG_T^{-1}}{dy}\partial_t R_k
 \big[(G_T^{-1}+m)M_{3,0}+Z_\tau M_{3,1}\big]
 \nonumber\\
 &\quad+2G_T^2 G_L^4\Delta
 \bigg[\frac{dG_T^{-1}}{dy}\partial_t R_k(2G_T^{-1}+m) -G_T^{-1}G_L^{-1}(\partial_t R_k)'\bigg]\bigg\}.
 \label{eq:db-zx}
\end{align}
The flows of $g_0$ and $Z_\tau$ are
\begin{align}
 \mathcal F_{g_0}
 &=2g_0\lambda m\partial_t R_k\Big\{
 M_{2,0}+4\big[m^2-(G_T^{-1})^2\big]M_{3,0}+8mZ_\tau M_{3,1}+4Z_\tau^2 M_{3,2}\Big\}
 \nonumber\\
 &\quad+\partial_t R_k G_L^2\big[
 X_1(1-6mG_L)-2\Delta g_0G_L(1-9mG_L)\big],
 \label{eq:db-g}\\[3pt]
 \mathcal F_{Z_\tau}
 &=2\lambda m\partial_t R_k Z_\tau M_{2,0}
 \nonumber\\
 &\quad-8\lambda m\partial_t R_k\Big\{
 (G_T^{-1}+m)[Z_\tau(G_T^{-1}+m)+g_0^2]M_{3,0}
+Z_\tau[10Z_\tau(G_T^{-1}+m)+3g_0^2]M_{3,1}
+9Z_\tau^3 M_{3,2}\Big\}
  \nonumber\\
 &\qquad
+24\lambda m\partial_t R_k\Big\{(G_T^{-1}+m)B^2M_{4,1}
+B\big[Z_\tau B+4A(G_T^{-1}+m)\big]M_{4,2}
+4A\big[Z_\tau B+A(G_T^{-1}+m)\big]M_{4,3}
+4A^2 Z_\tau M_{4,4}\Big\}
 \nonumber\\
 &\quad-\frac{\partial_t R_k}{2}G_L^2
 \big[W+4(\Delta Z_\tau-X_1 g_0)G_L+6\Delta g_0^2G_L^2\big].
 \label{eq:db-zt}
\end{align}
For $\Delta=X_1=W=0$, we recover the zero-temperature flow equations of non-relativistic bosons of Ref.~\cite{dupuisInfraredBehaviorSpectral2009}.

In the second cumulant, the flows of $\Delta$, $X_1$, and $W$ each
contain a frequency trace and a static term. We find
\begin{align}
 \mathcal F_{\Delta}
 &=-4\lambda\partial_t R_k\Big\{
 \Delta(6G_T^{-1}+5m)M_{2,0}
 +(6\Delta Z_\tau+X_1g_0)M_{2,1}\Big\}
 \nonumber\\
 &\quad+16\Delta\lambda\partial_t R_k\Big\{
 (G_T^{-1}+m)^2(2G_T^{-1}+m)M_{3,0}
 +2Z_\tau(G_T^{-1}+m)(3G_T^{-1}+2m)M_{3,1}
 \nonumber\\
 &\qquad
 +Z_\tau^2(6G_T^{-1}+5m)M_{3,2}
 +2Z_\tau^3 M_{3,3}\Big\}
 \nonumber\\
 &\quad+8X_1g_0\lambda\partial_t R_k\Big\{
 (G_T^{-1}+m)(2G_T^{-1}+m)M_{3,1}
 +Z_\tau(4G_T^{-1}+3m)M_{3,2}
 +2Z_\tau^2 M_{3,3}\Big\}
 \nonumber\\
 &\quad-8\Delta^2\partial_t R_k G_L^3
 [1-9mG_L+9(mG_L)^2],
 \label{eq:db-delta}\\[3pt]
 \mathcal F_{X_1}
 &=-4\lambda\partial_t R_k\Big\{
 X_1(3G_T^{-1}+4m)M_{2,0}
 +(3X_1Z_\tau+Wg_0)M_{2,1}\Big\}
 \nonumber\\
 &\quad+8X_1\lambda\partial_t R_k\Big\{
 (2G_T^{-3}+11mG_T^{-2}+6m^2G_T^{-1}-4m^3)M_{3,0}
 \nonumber\\
 &\qquad
 +2Z_\tau(3G_T^{-2}+6mG_T^{-1}-2m^2)M_{3,1}
 +Z_\tau^2(6G_T^{-1}+m)M_{3,2}
 +2Z_\tau^3 M_{3,3}\Big\}
 \nonumber\\
 &\quad-16\Delta g_0\lambda m\partial_t R_k\Big\{
 (3G_T^{-1}+m)M_{3,0}+Z_\tau M_{3,1}\Big\}
 \nonumber\\
 &\quad+8Wg_0\lambda\partial_t R_k\Big\{
 (G_T^{-1}+m)(2G_T^{-1}+m)M_{3,1}
 +Z_\tau(4G_T^{-1}+3m)M_{3,2}
 +2Z_\tau^2 M_{3,3}\Big\}
 \nonumber\\
 &\quad+96\Delta g_0\lambda m\partial_t R_k\Big\{
 (G_T^{-1}-m)(G_T^{-1}+m)^2 M_{4,0}
 +Z_\tau(G_T^{-1}-3m)(G_T^{-1}+m)M_{4,1}
 \nonumber\\
 &\qquad
 -Z_\tau^2(G_T^{-1}+3m)M_{4,2}
 -Z_\tau^3 M_{4,3}\Big\}
 \nonumber\\
 &\quad-48X_1\lambda m\partial_t R_k\Big\{
 G_T^{-1}G_L^{-1}(G_T^{-1}-m)(G_T^{-1}+m)M_{4,0}
 +2Z_\tau(G_T^{-3}-3m^2G_T^{-1}-m^3)M_{4,1}
 \nonumber\\
 &\qquad
 -mZ_\tau^2(6G_T^{-1}+5m)M_{4,2}
 -2Z_\tau^3G_L^{-1}M_{4,3}
 -Z_\tau^4M_{4,4}\Big\}
 \nonumber\\
 &\quad+8\Delta\partial_t R_k G_L^3\Big\{
 3\Delta g_0G_L[1-12mG_L+15(mG_L)^2]
 -2X_1[1-9mG_L+9(mG_L)^2]\Big\},
 \label{eq:db-xone}\\[3pt]
 \mathcal F_W
 &=32\lambda m\partial_t R_k\Big\{
 G_L^{-1}\big(g_0X_1M_{3,0}-2Z_\tau W M_{3,1}\big)
 +Z_\tau\big(g_0X_1M_{3,1}-2Z_\tau W M_{3,2}\big)\Big\}
 \nonumber\\
 &\quad-96\lambda m^2\partial_t R_k\Big\{
 (G_T^{-1}+m)(2G_T^{-1}+m)
 \big(g_0X_1M_{4,0}-2Z_\tau W M_{4,1}\big)
 \nonumber\\
 &\qquad
 +Z_\tau(4G_T^{-1}+3m)
 \big(g_0X_1M_{4,1}-2Z_\tau W M_{4,2}\big)
 +2Z_\tau^2\big(g_0X_1M_{4,2}-2Z_\tau W M_{4,3}\big)\Big\}
 \nonumber\\
 &\quad-4\partial_t R_k G_L^3\Big\{
 2X_1^2[1-9mG_L+9(mG_L)^2]
 +3\Delta W[1-9mG_L+12(mG_L)^2]
 \nonumber\\
 &\qquad
 -9\Delta g_0X_1G_L(1-2mG_L)(1-10mG_L)
 +4\Delta^2g_0^2G_L^2(1-6mG_L)(1-9mG_L)\Big\}.
 \label{eq:db-w}
\end{align}
The flows \eqref{eq:db-g} and \eqref{eq:db-xone} vanish for
$g_0=X_1=0$, so that the statistically particle-hole symmetric
subspace is invariant under the RG flow. Within this subspace,
both the frequency trace and the static term in \eqref{eq:db-w}
are proportional to $W$, so exact particle-hole symmetry $W=0$
is preserved as well.

\subsection{Flow of the dimensionless couplings}
\label{app:db-dimensionless}

We defined the dimensionless quantities in Eq.~\eqref{eq:dimensionless-physical}. Flows of $Z_x$ and $Z_\tau$ allow us to define anomalous dimensions,
\begin{align}
 \eta&=-\frac{1}{Z_x}\int_{\mathbf q}\mathcal F_{Z_x},
 & \eta_\tau&=-\frac{1}{Z_\tau}\int_{\mathbf q}\mathcal F_{Z_\tau}.
 \label{eq:db-etas}
\end{align}
Imposing that the kinetic energy and the second derivative in imaginary time have the same scaling defines a running dynamical exponent, in terms of a characteristic frequency $\Omega=k\sqrt{Z_x/Z_\tau}\sim k^z$,
\begin{equation}
 z=\partial_t\ln\Omega=1+\frac{\eta_\tau-\eta}{2}.
 \label{eq:db-dyn-exponent}
\end{equation}
Writing $\tilde c=N_c c$ with the factors $N_c$ expressed in powers of $k$ as defined in Eq.~\eqref{eq:dimensionless-physical}, let $\mathcal L_c=N_c\int_{\mathbf q}\mathcal F_c$ denote the flows in dimensionless units. Parametrizing the flow in terms of $t=\ln(k/\Lambda)$ gives
\begin{align}
 \partial_t\tilde\rho_0
   &=(2-d-z-\eta)\tilde\rho_0+\mathcal L_{\rho_0},\nonumber\\
 \partial_t\tilde\lambda
   &=(d+z-4+2\eta)\tilde\lambda+\mathcal L_{\lambda},\nonumber\\
 \partial_t\tilde\Delta
   &=(d-4+2\eta)\tilde\Delta+\mathcal L_{\Delta},\nonumber\\
 \partial_t\tilde g_0
   &=(z-2+\eta)\tilde g_0+\mathcal L_{g_0},
 \label{eq:db-dimensionless-betas}\\
 \partial_t\tilde X_1
   &=(d+z-4+2\eta)\tilde X_1+\mathcal L_{X_1},\nonumber\\
 \partial_t\tilde W
   &=(d+2z-4+2\eta)\tilde W+\mathcal L_W.\nonumber
\end{align}

The $\mathcal L_c$ can be read directly from the dimensionful integrands. Introducing $y=\mathbf q^2/k^2$ and $\tilde\omega=\omega/\Omega_k$, we replace the six couplings by their dimensionless counterparts. 

For a given $r(y)$, we have $\partial_t R_k/(k^2Z_x)=(2-\eta)r(y)-2yr'(y)$, since $\partial_t R_k(\mathbf{q})$ is taken at fixed momentum. Its derivative with respect to $y$, entering Eq.~\eqref{eq:db-zx}, is thus $(\partial_t R_k)'/(k^2 Z_x)=-\eta r'(y)-2yr''(y)$.

\section{Flow equations at arbitrary
\texorpdfstring{$\epsilon_\tau$}{ετ}
in the statistically particle-hole symmetric subspace}
\label{app:finite_eps_tau}

We discuss the modification of the flow equations of the previous section for arbitrary $\epsilon_\tau$, focusing on the statistically particle-hole symmetric subspace ($\mathbf{g}_0=\mathbf{X}_1=0$).

For all flows except those of $Z_\tau$, $\mathbf g_0$, $\mathbf X_1$ and $W$, the generalization from $\epsilon_\tau=1$ to arbitrary imaginary time dimension amounts to replacing each frequency integral by the corresponding $ \epsilon_\tau$-dimensional frequency integral. 
At zero temperature, we continue the frequency integral according to
\begin{equation}
\int_{-\infty}^{\infty}\frac{d\omega}{2\pi}
\ \longrightarrow\
\int\frac{d^{\epsilon_\tau}\boldsymbol\omega}{(2\pi)^{\epsilon_\tau}},
\end{equation}
where $\boldsymbol\omega$ is now understood as an $\epsilon_\tau$-dimensional vector, and thus
\begin{equation}
    M_{n,m}\longrightarrow M_{n,m}^{(\epsilon_\tau)}.
\end{equation}

After angular averaging, the integrand depends only on $\omega=|\boldsymbol\omega|$, and the integral of a rotationally invariant (in $\boldsymbol\omega$) function becomes
\begin{equation}
\int\frac{d^{\epsilon_\tau}\boldsymbol\omega}{(2\pi)^{\epsilon_\tau}}
f(\omega^2)
=
\frac{2}{(4\pi)^{\epsilon_\tau/2}\Gamma(\epsilon_\tau/2)}
\int_0^\infty d\omega\,\omega^{\epsilon_\tau-1}f(\omega^2).
\end{equation}

Applying this modification to Eq.~\eqref{eq:db-master}, and writing $D(\omega^2)=A(\omega^2+\omega_+^2)(\omega^2+\omega_-^2)$, 
\begin{equation}
\omega_\pm^2=\frac{B\pm\sqrt{B^2-4 A C}}{2 A}
\label{eq:pole-energies}
\end{equation}
in the notation of Eq.~\eqref{eq:db-determinant}, gives
\begin{equation}
M_{n,m}^{(\epsilon_\tau)}
=
\frac{2}{(4\pi)^{\epsilon_\tau/2}\Gamma(\epsilon_\tau/2)}
\int_0^\infty d\omega\,
\frac{\omega^{2m+\epsilon_\tau-1}}
     {A^n(\omega^2+\omega_+^2)^n(\omega^2+\omega_-^2)^n}.
\label{eq:db-moments-epstau}
\end{equation}
Once again, they can be obtained from the master integral
\begin{equation}
M_{1,0}^{(\epsilon_\tau)} =
\frac{\Gamma \left(1-\frac{\epsilon_\tau }{2}\right)}{A(4\pi)^{\epsilon_\tau/2}}\frac{   \left(\omega_+^2 \omega_-^{\epsilon_\tau}-\omega_-^2 \omega_+^{\epsilon_\tau }\right)}{\omega_+^2\omega_-^2 (\omega_+^2-\omega_-^2)},
\end{equation}
which reduces to Eq.~\eqref{eq:db-master} for $\epsilon_\tau=1$.

The flows of couplings involving time derivatives (e.g. $Z_\tau$ and $\mathbf{g}_0$) require one additional modification. We have to consider the external frequency $\boldsymbol{w}$ as a vector, expand to the order required, and average over the direction of the internal frequency $\boldsymbol{\omega}$. For any rotationally symmetric function $f(\omega^2)$ in frequency, one gets (with $\omega_i$ the $i$-th component of the frequency vector $\boldsymbol{\omega}$)
\begin{equation}
\int_{\boldsymbol{\omega}}\omega_i\omega_j f(\omega^2)
=\frac{\delta_{ij}}{\epsilon_\tau}
  \int_{\boldsymbol{\omega}}\omega^2 f(\omega^2).
\end{equation}

Thus a term $(\boldsymbol{\omega}\cdot\boldsymbol{w})^2 f(\omega^2)$ contributes $w^2\omega^2 f(\omega^2)/\epsilon_\tau$ after angular integration. On the other hand, an integrand like $w^2\omega^2 f(\omega^2)$ does not generate a factor $1/\epsilon_\tau$. At $\epsilon_\tau=1$, since there is only one frequency component, there is no difference between these two types of contributions.

We evaluate the flows of $Z_\tau$ and $W$ in the SPH subspace and linearize those of $\mathbf g_0$ and $\mathbf X_1$ about this subspace.
All frequency moments are therefore evaluated at $\mathbf g_0=0$,
where
\[
 D(\omega^2)
 =(G_T^{-1}+Z_\tau\omega^2)(G_L^{-1}+Z_\tau\omega^2),
 \qquad B=2Z_\tau(G_T^{-1}+m).
\]
We suppress the superscript $(\epsilon_\tau)$ on $M_{n,j}$. For the one-copy couplings we obtain
\begin{align}
 \mathcal F_{\mathbf g_0}
 &=2\mathbf g_0\lambda m\,\partial_t R_k\Big\{
 M_{2,0}+4\big[m^2-(G_T^{-1})^2\big]M_{3,0}
 +\frac{8Z_\tau}{\epsilon_\tau}
 \big[m+(1-\epsilon_\tau)G_T^{-1}\big]M_{3,1}
 +4Z_\tau^2\left(\frac{2}{\epsilon_\tau}-1\right)M_{3,2}
 \Big\}
 \nonumber\\
 &\quad+\partial_t R_k\,G_L^2\Big[
 \mathbf X_1(1-6mG_L)
 -2\Delta\mathbf g_0G_L(1-9mG_L)\Big],
 \label{eq:db-g-epstau}\\[3pt]
 \left.\mathcal F_{Z_\tau}\right|_{\rm SPH}
 &=2\lambda m\,\partial_t R_k\,Z_\tau M_{2,0}
 \nonumber\\
 &\quad-8\lambda m\,\partial_t R_k\Big\{
 Z_\tau(G_T^{-1}+m)^2 M_{3,0}
 +\frac{2(\epsilon_\tau+4)}{\epsilon_\tau}
 Z_\tau^2(G_T^{-1}+m)M_{3,1}
 +\frac{\epsilon_\tau+8}{\epsilon_\tau}Z_\tau^3 M_{3,2}
 \Big\}
 \nonumber\\
 &\quad+\frac{24\lambda m\,\partial_t R_k}{\epsilon_\tau}
 \Big\{(G_T^{-1}+m)B^2 M_{4,1}
 +B\big[Z_\tau B+4A(G_T^{-1}+m)\big]M_{4,2}
 \nonumber\\
 &\qquad
 +4A\big[Z_\tau B+A(G_T^{-1}+m)\big]M_{4,3}
 +4A^2Z_\tau M_{4,4}\Big\}
 \nonumber\\
 &\quad-\frac{\partial_t R_k}{2}G_L^2
 \big[W+4\Delta Z_\tau G_L\big].
 \label{eq:db-zt-epstau}
\end{align}

In the second cumulant, the factorized form of $D(\omega^2)$
allows us to express the frequency trace in the linearized flow of
$\mathbf X_1$ entirely in terms of $M_{3,j}$ and $M_{4,j}$. We find
\begin{align}
 \mathcal F_{\mathbf X_1}
 &=4\lambda\mathbf X_1\,\partial_t R_k\Big\{
 \big[G_T^{-3}+4m^2G_T^{-1}+4m^3\big]M_{3,0}
 \nonumber\\
 &\qquad
 +Z_\tau\Big[3G_T^{-2}+4m^2
 +\frac{4m}{\epsilon_\tau}(G_T^{-1}+m)\Big]M_{3,1}
 +Z_\tau^2\Big[3G_T^{-1}+\frac{4m}{\epsilon_\tau}\Big]M_{3,2}
 +Z_\tau^3M_{3,3}\Big\}
 \nonumber\\
 &\quad+16\Delta\mathbf g_0\lambda m\,\partial_t R_k\Big\{
 \big[3G_T^{-3}-mG_T^{-2}-8m^2G_T^{-1}-6m^3\big]M_{4,0}
 \nonumber\\
 &\qquad
 +Z_\tau\Big[9G_T^{-2}-2mG_T^{-1}-8m^2
 -\frac{2}{\epsilon_\tau}
 \big(5G_T^{-2}+10mG_T^{-1}+6m^2\big)\Big]M_{4,1}
 \nonumber\\
 &\qquad
 +Z_\tau^2\Big[9G_T^{-1}-m
 -\frac{20}{\epsilon_\tau}(G_T^{-1}+m)\Big]M_{4,2}
 +Z_\tau^3\left(3-\frac{10}{\epsilon_\tau}\right)M_{4,3}
 \Big\}
 \nonumber\\
 &\quad+\frac{4W\mathbf g_0\lambda\,\partial_t R_k}{\epsilon_\tau}
 \Big\{\big[3G_T^{-2}+4mG_T^{-1}+2m^2\big]M_{3,1}
 +2Z_\tau(3G_T^{-1}+2m)M_{3,2}
 +3Z_\tau^2M_{3,3}\Big\}
 \nonumber\\
 &\quad+8\Delta\,\partial_t R_k\,G_L^3\Big\{
 3\Delta\mathbf g_0G_L\big[1-12mG_L+15(mG_L)^2\big]
 -2\mathbf X_1\big[1-9mG_L+9(mG_L)^2\big]\Big\}.
 \label{eq:db-xone-epstau}
\end{align}

In the SPH subspace, the frequency trace in the flow of $W$
carries an overall factor $1/\epsilon_\tau$. The static term
involves only zero-frequency propagators. The resulting flow is
\begin{align}
 \left.\mathcal F_W\right|_{\rm SPH}
 &=-\frac{64\lambda m Z_\tau W\,\partial_t R_k}{\epsilon_\tau}
 \Big\{G_L^{-1}M_{3,1}+Z_\tau M_{3,2}
 \nonumber\\
 &\qquad
 -3m\Big[(G_T^{-1}+m)(2G_T^{-1}+m)M_{4,1}
 +Z_\tau(4G_T^{-1}+3m)M_{4,2}
 +2Z_\tau^2M_{4,3}\Big]\Big\}
 \nonumber\\
 &\quad-12\Delta W\,\partial_t R_k\,G_L^3
 \big[1-9mG_L+12(mG_L)^2\big].
 \label{eq:db-w-epstau}
\end{align}
Equations~\eqref{eq:db-g-epstau} and \eqref{eq:db-xone-epstau}
vanish for $\mathbf g_0=\mathbf X_1=0$. Within this subspace,
Eq.~\eqref{eq:db-w-epstau} is proportional to $W$, so exact
particle-hole symmetry is preserved when $W=0$.

Finally, the dimensionless flow equations then read
\begin{equation}
\begin{split}
        \partial_t \tilde{\rho}_0 &= (2-d-\epsilon_\tau z-\eta)\tilde{\rho}_0
    + \mathcal{L}_{\rho_0}, \\
    \partial_t \tilde{\lambda} &= (d+\epsilon_\tau z-4+2\eta)\tilde{\lambda}
    + \mathcal{L}_{\lambda}, \\
    \partial_t \tilde{\Delta} &= (d-4+2\eta)\tilde{\Delta}
    + \mathcal{L}_{\Delta}, \\
    \partial_t \tilde{\mathbf{g}}_0 &= (z-2+\eta)\tilde{\mathbf{g}}_0
    + \mathcal{L}_{\mathbf{g}_0}, \\
    \partial_t \tilde{\mathbf{X}}_1 &= (d+z-4+2\eta)\tilde{\mathbf{X}}_1
    + \mathcal{L}_{\mathbf{X}_1}, \\
    \partial_t \tilde{W} &= (d+2z-4+2\eta)\tilde{W}
    + \mathcal{L}_{W}.
\end{split}
    \label{eq:dimensionless-flows}
\end{equation}

\section{Derivation of the double-\texorpdfstring{$\epsilon$}{epsilon} expansion}
\label{app:db-double-expansion}

We will show how to recover the one-loop perturbative double expansion flow equations of  Mukhopadhyay and Weichman \cite{Mukhopadhyay1996}.
We work in the SPH subspace $\mathbf{g}_0=\mathbf{X}_1=0$, using the equations derived in App.~\ref{app:finite_eps_tau}. The expansion is in $4-d=\epsilon+\epsilon_\tau$. The longitudinal mass $2\tilde\lambda\tilde\rho_0$ and the coupling constants $\tilde\Delta$ and $\tilde\lambda$ are assumed of order $\epsilon,\epsilon_\tau$. The anomalous dimension $\eta$ is of second order and is therefore neglected. We keep $\tilde W$ finite when counting powers of $\epsilon$ and $\epsilon_\tau$.

\subsection{Static disorder contributions}
At the minimum, the dimensionless static transverse propagator is
\begin{equation}
 \tilde G(y)\equiv\tilde G_T(y)
 =Z_x k^2 G_T(\mathbf q,0)=\frac{1}{y+r(y)} .
\end{equation}
The dimensionless longitudinal propagator is $\tilde G_L(y)=Z_x k^2 G_L(\mathbf q,0)= \tilde G(y)/[1+2\tilde\lambda\tilde\rho_0  \tilde G(y)]$.
A loop whose internal frequency is fixed by a disorder vertex therefore has the expansion
\begin{align}
 \int_{\mathbf q}\partial_t r\,\tilde G_L^n\tilde G_T^m
 &=\int_{\mathbf q}\partial_t r\, \tilde G^{n+m}
 \big[1-2n\tilde\lambda\tilde\rho_0\, \tilde G
 +O((\tilde\lambda\tilde\rho_0)^2)\big],
 \label{eq:db-static-expansion}
\end{align}
where $\partial_t r=2(r-yr')$.
Using Eq.~\eqref{eq:db-measure}, we have
\begin{align}
 \int_{\mathbf q}\partial_t r\,\tilde G^n &=4v_d J_n^{(d)}, &
 J_n^{(d)}&=\int_0^\infty dy\,y^{d/2-1}
 \frac{r-yr'}{(y+r)^n}.
 \label{eq:db-pert-threshold}
\end{align}
To lowest order in $4-d$, one has
\begin{align}
 J_n^{(d)}&=J_n^{(4)}
 -\frac{4-d}{2}\int_0^\infty dy\,y\ln y\,
 \frac{r-yr'}{(y+r)^n}+O\big((4-d)^2\big).
 \label{eq:db-pert-jacobian}
\end{align}
Note that $J_3^{(4)}$ is independent of the regulator function $r(y)$, as long as the latter vanishes at infinity, as one finds
\begin{equation}
 J_3^{(4)}=\frac12\left[\left(\frac{y}{y+r}\right)^2\right]_0^\infty
 =\frac12,\quad\quad\quad
 \left.\int_{\mathbf q}\partial_t r\,\tilde{G}^3\right|_{d=4}=2v_4 .
 \label{eq:db-pert-universal}
\end{equation}
This is related to the scheme-independence (i.e. regulator independence) of the one-loop beta function of $\lambda$, see e.g. \cite{Berges2002}.

\subsection{Frequency integrals}

From Eq.~\eqref{eq:db-moments-epstau}, we find that, in the limit $\epsilon_\tau\to0$,
\begin{align}
 M_{n,0}&=(\omega_+^2\omega_-^2)^{-n}+O(\epsilon_\tau),\nonumber\\
 M_{n,j}&=O(\epsilon_\tau),\qquad j\geq1,
 \label{eq:db-pert-frequency}
\end{align}
where we use dimensionless quantities ($Z_\tau=1$). Thus, to lowest order in $\epsilon_\tau$, the frequency integrals reduce to the value of the integrand at zero frequency, except in the flows of $Z_\tau$, $\mathbf{g}_0$, $\mathbf{X}_1$ and $W$, where factors of $1/\epsilon_\tau$ arise from angular integrations.

To lowest order in the longitudinal mass, we have $\omega_+^2=\omega_-^2=\tilde G^{-1}$, and
\begin{align}
 M_{n,0}
 &=\frac{\tilde G^{2n-\epsilon_\tau/2}}{(4\pi)^{\epsilon_\tau/2}}
 \frac{\Gamma(2n-\epsilon_\tau/2)}{\Gamma(2n)}\nonumber\\
 &=\tilde G^{2n}\bigg\{1+\frac{\epsilon_\tau}{2}
 \left[\ln\frac{\tilde G^{-1}}{4\pi}-\psi(2n)\right]
 +O(\epsilon_\tau^2)\bigg\},
 \label{eq:db-pert-frequency-equal}
\end{align}
where $\psi$ is the digamma function.

As in the case of the static disorder contributions, the leading terms in the flows of the quartic couplings involve the regulator-independent integral \eqref{eq:db-pert-universal}. For instance, the contribution proportional to $\tilde\lambda^2$ in Eq.~\eqref{eq:db-lambda} reads
\begin{align*}
 &\tilde\lambda^2\int_{\mathbf q}\partial_t r
 \left(-30\tilde G^{-1}M_{2,0}+40\tilde G^{-3}M_{3,0}\right)\\
 &\qquad=10\tilde\lambda^2\int_{\mathbf q}\partial_t r\,\tilde G^3\\
 &\qquad=20v_4\tilde\lambda^2
\end{align*}
to lowest order in $\epsilon$ and $\epsilon_\tau$. The corrections of order $\epsilon_\tau$ to the frequency integrals, as those of order $4-d$ to the momentum integrals, are generally regulator dependent.

\subsection{Normalization of the disorder coupling
\texorpdfstring{$\tilde W$}{W̃}}
The leading $\tilde\lambda^2$, $\tilde\lambda\tilde\Delta$,
$\tilde\Delta^2$ and $\tilde\Delta\tilde W$ terms in the one-loop flows \eqref{eq:flowW} involve $J_3^{(4)}$, which is universal. However, the $\tilde W^2$ term, which comes from the temporal anomalous dimension $\eta_\tau$, is not. Indeed, Eqs.~\eqref{eq:db-zt} and  \eqref{eq:db-etas} give at leading order in the mass
\begin{equation}
 \left.\eta_\tau\right|_{\tilde W}
 =\frac{\tilde W}{2}\int_{\mathbf q}\partial_t r\,\tilde G^2
 =2v_d J_2^{(d)}\tilde W .
 \label{eq:db-pert-eta-w}
\end{equation}
Through $2z\tilde W$ in Eq.~\eqref{eq:db-dimensionless-betas}, this contributes $2v_d J_2^{(d)}\tilde W^2$ to the flow equation of $\tilde W$. In the $\tilde\Delta\tilde W$ term the direct vertex contribution and the $\tilde\Delta$ part of $\eta_\tau$ instead give $(-12+2)\tilde\Delta\tilde W\int_{\mathbf q}\partial_t r\,\tilde G^3$. Evaluating the integrals in dimension four, and retaining $v_d$ as the common geometric factor, the one-loop terms in the flow of $\tilde W$ are
\begin{equation}
 \partial_t\tilde W=(d-2)\tilde W+
 v_d\tilde W\big[2J_2^{(4)}\tilde W-20\tilde\Delta\big]+\cdots .
\end{equation}
This flow equation thus depends on the regulator (Eq.~\eqref{eq:flowW} was given for the $\theta$ regulator). However, this term can be absorbed in a redefinition of the coupling, e.g. $\tilde W_{\rm W}=2J_2^{(4)}\tilde W$, which yields for all regulators
\begin{equation}
 \partial_t\tilde W_{\rm W}=(d-2)\tilde W_{\rm W}
 +v_d\tilde W_{\rm W}(\tilde W_{\rm W}-20\tilde\Delta)+\cdots .
 \label{eq:db-pert-weichman}
\end{equation}
Note that $\tilde W$ also enters the flow of $\tilde{\mathbf{g}}_0$ through $z$, i.e. only through the combination $v_d J_2^{(d)}\tilde W$. The perturbative flow of $\tilde{\mathbf{g}}_0$ is therefore regulator independent using the redefinition above.

\bibliography{bibli}

\end{document}